\documentclass[compsoc,conference,a4paper,10pt,times]{IEEEtran}
\IEEEoverridecommandlockouts

\usepackage{tikz}
\usetikzlibrary{shapes.geometric, arrows.meta, positioning, fit, backgrounds, patterns, decorations.pathreplacing, decorations.pathmorphing, calc}
\usepackage{graphicx}

\usepackage{fontawesome5}
\graphicspath{{images/}}

\usepackage{amsmath}

\usepackage{siunitx}

\usepackage{pifont}

\usepackage{multirow}
\usepackage{booktabs}
\usepackage{colortbl}
\usepackage{threeparttable}
\definecolor{tablerowgray}{gray}{0.92}

\usepackage{minted}
\setminted{
  bgcolor=gray!10,
  frame=lines,
  framesep=2pt,
  linenos,
  numbersep=5pt,
  xleftmargin=12pt,
  fontsize=\footnotesize,
  breaklines,
  tabsize=2
}

\usepackage{defs}

\usepackage{url}

\newcommand{\circnum}[1]{\ding{\numexpr201+#1\relax}}

\newcommand{\M}[1]{\texorpdfstring{$M_#1$}{M#1}}

\begin{document}

\date{}

\title{\toolname: High-Frequency GPU Side Channels in the Browser\\via Command Queue Contention}

\author{\IEEEauthorblockN{Tobias Wienand}
\IEEEauthorblockA{Ruhr University Bochum}
\and
\IEEEauthorblockN{Anirban Chakraborty}
\IEEEauthorblockA{Max Planck Institute for\\Security and Privacy}
\and
\IEEEauthorblockN{Flavio Toffalini}
\IEEEauthorblockA{Ruhr University Bochum}}

\maketitle

\begin{abstract}

Modern web browsers mitigate side-channel attacks by isolating resources and
restricting timing precision on shared components.
Prior work has shown that shared GPU resources can nonetheless be leveraged for
browser-based side channels.
However, existing approaches either suffer from a limited sampling rate or
depend on microarchitectural assumptions that constrain their generality.

In this work, we present \toolname, a high-frequency probe built from
commonly available JavaScript APIs.
By analyzing the browser-to-GPU execution path, we identify browser-specific 
synchronization behavior that allows sandboxed JavaScript to actively probe the 
shared GPU queue and observe contention. 
Across four machines, \toolname achieves sampling rates of \SI{\RateLo}{\kilo\hertz} 
to \SI{\RateHi}{\kilo\hertz}, more than two orders of magnitude higher than passive, 
display-refresh-bound browser probes and 3$\times$--10$\times$ higher than prior GPU 
command-queue contention probe. 
We demonstrate the practical implications of this channel through two attacks from 
sandboxed JavaScript: video fingerprinting, achieving 
\VFPMThreeThirty\%--\VFPMOneThirty\% top-1 accuracy on 50 YouTube videos, and website 
fingerprinting, achieving \WFPMFourTopOne\%--\WFPMThreeTopOne\% top-1 accuracy across 
100 websites. 
We further evaluate the attacks under standard Spectre mitigations and quantify the 
impact of concurrent website activity on fingerprinting accuracy.
We have disclosed our findings to major browser vendors such as Google,
Mozilla, and Apple, who acknowledged the risk.

\end{abstract}

\section{Introduction}
\label{sec:intro}

Web browsers have become the dominant computing platform to consume multimedia
content and handle sensitive data.
To support a rich user experience, modern browsers expose low-level access to
GPU resources through standards such as WebGL~\cite{webgl2spec},
WebGPU~\cite{webgpuspec}, and WebNN~\cite{webnnspec}, thus enabling
GPU-accelerated computation in web pages.
Among these, WebGL, based on OpenGL ES, is the most widely deployed GPU API,
supported across all major browsers~\cite{caniusewebgl2}.
Since these interfaces can be potentially used by untrusted JavaScript code, it
is crucial to examine the security implications of exposing GPU execution to
untrusted sources.

The browser threat model imposes strict constraints on adversarial capabilities,
who are limited to sandboxed JavaScript execution, without native-code
privileges, direct control over GPU scheduling, or high-resolution hardware
timers.
Therefore, all GPU interactions are mediated by browser APIs, the browser's own
scheduler, and synchronization mechanisms.
Because the GPU's graphics engine processes each context's requests sequentially, concurrent requests become an
exploitable side channel, allowing attackers to leak victim information from
isolated web pages.
Existing research on GPU side channels can be broadly categorized into two classes: 
native-code and browser-based attacks.
Native-code attacks leverage code in the victim host machine that
interacts with the GPU APIs, enabling fine-grained control over GPU execution
and high-resolution measurements~\cite{renderedinsecure, leakybuddies}.
Browser-based attacks, in contrast, operate within the JavaScript sandbox,
either by exploiting GPU-specific microarchitectural properties~\cite{glitch,
webgpuspy, drivebyattack, gpuzip} or by passively observing externally visible
effects~\cite{renderingcontention}.
While native-code approaches achieve high measurement fidelity, they are
incompatible with the browser threat model, whereas browser-based techniques
remain constrained by coarse-grained timing sources or sampling rates bound
to the display refresh rate.

Despite a growing body of browser-based GPU side-channel attacks, current
threats exhibit a relatively low sampling rate, which limits the range of
attacks that can be mounted from the JavaScript sandbox.
For instance, Wu et al.~\cite{renderingcontention} describe an attack based on
observing frame timing, which achieves a sampling rate of only
10--60\,\si{\hertz} and is fundamentally bounded by the browser's
animation-frame rate.
As a result, such attacks cannot resolve sub-frame GPU workloads.
As modern browsers employ interactive media, high-frequency probes are paramount
to leak victim activities such as video playing, private video conferences, or
detecting illegal access to banned material.

In this work, we present \toolname, a probing mechanism that allows sandboxed
JavaScript code to achieve a high sampling rate.
We first analyze the path of WebGL commands from the renderer
process to the GPU in modern browsers such as Chromium, Firefox, and Safari.
This analysis reveals two key observations that enable our probe: renderer processes of different origins submit their GPU work through a shared GPU process and kernel driver, and the blocking behavior of \texttt{gl.finish} varies across browsers.
Concretely, \toolname continuously injects a minimal GPU task followed by \texttt{gl.finish}
into the GPU queue, and measures the interval between two invocations through
common JavaScript primitives.
In Firefox, \texttt{gl.finish} blocks until the queue drains; in
Chromium and Safari, where it does not block, the probe saturates the command buffer and
observes the resulting backpressure.
This active design  overcomes the limitations of prior
work~\cite{renderingcontention}, which measures GPU load passively by observing
when frames are delivered and is therefore bounded by the display refresh rate.
In contrast, the sampling rate of \toolname is limited only by GPU queue throughput.

Across four machines, \toolname achieves sampling rates ranging from \SI{\RateLo}{\kilo\hertz} to \SI{\RateHi}{\kilo\hertz}, exceeding those of browser-based probes bound to the display refresh rate~\cite{renderingcontention} by more than two orders of magnitude and those of the strongest native-code GPU contention probe~\cite{renderedinsecure} by an order of magnitude.
We use this capability to demonstrate, to the best of our knowledge, the first
GPU-based video fingerprinting attack from sandboxed JavaScript, achieving
\VFPMThreeThirty\%--\VFPMOneThirty\% top-1 accuracy across four machines on
50 of the most viewed YouTube music videos.
For broader context, SnailLoad~\cite{snailload} reports comparable accuracies on a comparatively smaller set of 10 videos but through a fundamentally different network-latency-based channel. 
Liu et al.~\cite{c3f} recently demonstrated that GPU command queue contention can be exploited to establish a covert channel between cooperating pages, leaving side-channel attacks unexplored. 
In contrast, we exploit this contention for side-channel attacks and achieve 3$\times$--10$\times$ higher sampling rates than their probe across tested machines (\autoref{tab:comparison}).
To understand the source of this leakage, we conduct a causal analysis of the rendering pipeline by instrumenting multiple stages of Chromium's GPU workflow, down to the kernel. 
Our analysis shows that the probe tracks victim GPU work at each instrumented stage (\autoref{sec:causation}). 
Across \CausSites~real websites, this coupling scales with the amount of GPU work performed by the victim and disappears for websites with little GPU activity.

Beyond video fingerprinting, we also demonstrate website fingerprinting.
Our evaluation setup covers integrated and discrete GPUs, major browsers
(Safari, Chromium, and Firefox), and operating systems (Windows, Linux, and
macOS).
In a closed-world website fingerprinting, we achieve
\WFPMFourTopOne\%--\WFPMThreeTopOne\% top-1 accuracy across the four machines,
with \OWMOnePrecision\%--\OWMThreePrecision\% precision in open-world scenarios.

We responsibly disclosed our findings to browser vendors such as Google,
Mozilla, and Apple, who acknowledged the risk.
Moreover, we will release our source code upon acceptance to ensure
reproducibility.

In summary, our contributions are:
\begin{itemize} \itemsep0em
  \item \textbf{\toolname:} An active probing mechanism enabling high-frequency sampling 
  suitable for cross-origin attacks, unlocking reliable video fingerprinting from sandboxed 
  JavaScript code (\autoref{sec:attack}).
    \item \textbf{Causation analysis:} We trace the probe signal through
    Chromium's browser-to-GPU stack, identify command-buffer backpressure as its
    observation path, and quantify how it couples with the GPU work from victim (\autoref{sec:causation}).
  \item \textbf{Attack Case Studies:} Comprehensive case studies involving
  multiple attack scenarios demonstrating the effectiveness of \toolname's
  capabilities in both controlled and realistic scenarios
  (\autoref{sec:evaluation}).
\end{itemize}

\section{Background}
\label{sec:background}

\subsection{Browser Architecture Fundamentals}
\label{sec:background:browser}

Modern web browsers rely on a multi-process architecture for security and
performance.
Chromium-based browsers and Firefox implement site isolation via renderer
processes, which handle each website or \textit{iframe} and parse its HTML,
CSS, and JavaScript.
Each renderer process is sandboxed, performing privileged actions only through
an Inter-Process Communication (IPC) interface, so even a fully compromised
renderer stays contained.

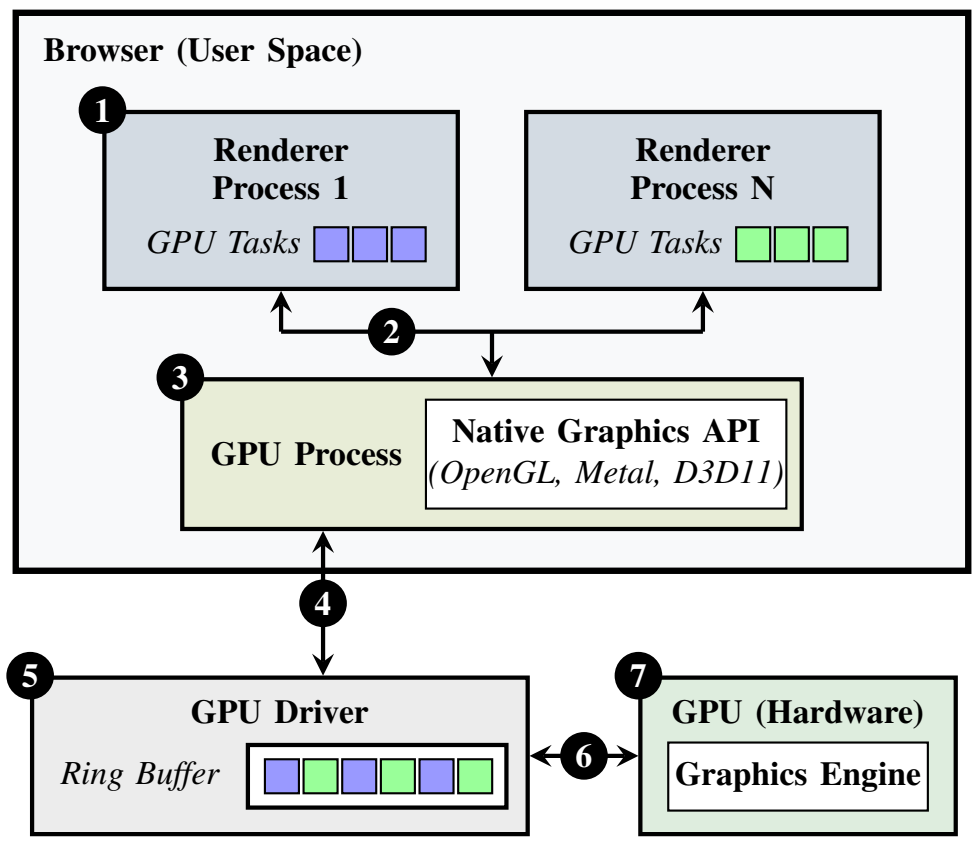
\begin{figure}[t]
  \centering
  \begin{tikzpicture}[
    scale=0.90, transform shape,
    >=stealth,
    node distance=0.3cm,
    renderer/.style={
      rectangle, draw, thick,
      minimum width=0.35\columnwidth-0.3cm,
      minimum height=1.3cm,
      fill={rgb,255:red,0;green,53;blue,96},
      fill opacity=0.15,
      text opacity=1,
      font=\scriptsize\bfseries,
      align=center
    },
    gpuprocess/.style={
      rectangle, draw, thick,
      minimum width=0.55\columnwidth,
      minimum height=1.1cm,
      fill={rgb,255:red,141;green,174;blue,16},
      fill opacity=0.15,
      text opacity=1,
      font=\scriptsize\bfseries
    },
    kernelbox/.style={
      rectangle, draw, thick,
      minimum width=0.44\columnwidth,
      minimum height=1.15cm,
      fill=gray!15,
      font=\scriptsize\bfseries
    },
    gpuhw/.style={
      rectangle, draw, thick,
      minimum width=0.28\columnwidth,
      minimum height=1.15cm,
      fill={rgb,255:red,34;green,139;blue,34},
      fill opacity=0.15,
      font=\scriptsize\bfseries
    },
    browserbox/.style={
      rectangle, draw, very thick,
      fill={rgb,255:red,0;green,53;blue,96},
      fill opacity=0.03
    },
    queue/.style={
      rectangle, draw,
      minimum width=0.25cm, minimum height=0.25cm
    },
    arrow/.style={->, thick},
    nummarker/.style={
      circle, fill=black, text=white, font=\scriptsize\bfseries,
      minimum size=0.35cm, inner sep=0pt
    }
  ]

  \node[browserbox, minimum width=7cm, minimum height=4.1cm] (browser) at (0,0) {};
  \node[below right=0.08cm and 0.1cm of browser.north west, font=\scriptsize\bfseries, anchor=north west] {Browser (User Space)};

  \node[renderer] (r1) at ([yshift=-1.40cm, xshift=-1.55cm]browser.north) {};
  \node[renderer] (r2) at ([yshift=-1.40cm, xshift=1.55cm]browser.north) {};
  \node[font=\scriptsize\bfseries, anchor=north, align=center] at ([yshift=-0.08cm]r1.north) {Renderer\\Process 1};
  \node[font=\scriptsize\bfseries, anchor=north, align=center] at ([yshift=-0.08cm]r2.north) {Renderer\\Process N};

  \node[font=\scriptsize\itshape, anchor=south west] at ([yshift=0.15cm, xshift=0.2cm]r1.south west) {GPU Tasks};
  \node[queue, fill=blue!40, anchor=south west] at ([yshift=0.21cm, xshift=1.55cm]r1.south west) (t1a) {};
  \node[queue, fill=blue!40, right=0.02cm of t1a] (t1b) {};
  \node[queue, fill=blue!40, right=0.02cm of t1b] (t1c) {};

  \node[font=\scriptsize\itshape, anchor=south west] at ([yshift=0.15cm, xshift=0.2cm]r2.south west) {GPU Tasks};
  \node[queue, fill=green!40, anchor=south west] at ([yshift=0.21cm, xshift=1.55cm]r2.south west) (t2a) {};
  \node[queue, fill=green!40, right=0.02cm of t2a] (t2b) {};
  \node[queue, fill=green!40, right=0.02cm of t2b] (t2c) {};

  \node[gpuprocess, below=2.7cm of browser.north] (gpuproc) {};
  \node[font=\scriptsize\bfseries, anchor=west] at ([xshift=0.1cm]gpuproc.west) {GPU Process};
  \node[rectangle, draw, minimum width=0.32\columnwidth, minimum height=0.8cm, fill=white, anchor=east] at ([xshift=-0.12cm]gpuproc.east) (nativeapi) {};
  \node[font=\scriptsize\bfseries, anchor=north] at ([yshift=-0.02cm]nativeapi.north) {Native Graphics API};
  \node[font=\scriptsize\itshape, anchor=south] at ([yshift=0.02cm]nativeapi.south) {(OpenGL, Metal, D3D11)};

  \node[kernelbox, below=0.75cm of browser.south, xshift=-0.14\columnwidth-0.4cm] (ksched) {};
  \node[font=\scriptsize\bfseries, anchor=north] at ([yshift=-0.05cm]ksched.north) {GPU Driver};
  \node[font=\scriptsize\itshape, anchor=west] at ([xshift=0.1cm, yshift=-0.15cm]ksched.west) {Ring Buffer};
  \fill[fill=white] ([xshift=1.6cm, yshift=0.08cm]ksched.west) rectangle ([xshift=3.5cm, yshift=-0.38cm]ksched.west);
  \draw[thick] ([xshift=1.6cm, yshift=0.08cm]ksched.west) rectangle ([xshift=3.5cm, yshift=-0.38cm]ksched.west);
  
  \node[queue, fill=blue!40] at ([xshift=1.85cm, yshift=-0.15cm]ksched.west) (q1) {};
  \node[queue, fill=green!40, right=0.02cm of q1] (q2) {};
  \node[queue, fill=blue!40, right=0.02cm of q2] (q3) {};
  \node[queue, fill=green!40, right=0.02cm of q3] (q4) {};
  \node[queue, fill=blue!40, right=0.02cm of q4] (q5) {};
  \node[queue, fill=green!40, right=0.02cm of q5] (q6) {};

  \node[gpuhw, right=0.8cm of ksched] (gpuhw) {};
  \node[font=\scriptsize\bfseries, anchor=north] at ([yshift=-0.05cm]gpuhw.north) {GPU (Hardware)};
  \node[rectangle, draw, minimum height=0.5cm, fill=white, font=\scriptsize\bfseries, inner sep=0.05cm, anchor=south] at ([yshift=0.18cm]gpuhw.south) (gfxengine) {Graphics Engine};

  \coordinate (hline) at ([yshift=-0.3cm]r1.south);
  \draw[<-, thick] (r1.south) -- (hline);
  \draw[<-, thick] (r2.south) -- ([yshift=-0.3cm]r2.south);
  \draw[thick] ([yshift=-0.3cm]r1.south) -- ([yshift=-0.3cm]r2.south);
  \coordinate (midpoint) at ($(r1.south)!0.5!(r2.south)$);
  \coordinate (hlinemid) at ([yshift=-0.3cm]midpoint);
  \draw[arrow] (hlinemid) -- ([yshift=0cm]gpuproc.north);

  \coordinate (arrowstart) at ([xshift=-0.15\columnwidth]gpuproc.south);
  \coordinate (arrowend) at (arrowstart |- ksched.north);
  \draw[<->, thick] (arrowstart) -- (arrowend);
  \coordinate (arrowmid) at ($(arrowstart)!0.5!(arrowend)$);
  \node[nummarker] at (arrowmid) {4};

  \draw[<->, thick] (ksched.east) -- (gpuhw.west);
  \node[nummarker] at ($(ksched.east)!0.5!(gpuhw.west)$) {6};

  \node[nummarker] at (r1.north west) {1};
  \node[nummarker] at ([xshift=-0.5cm]hline -| r1.east) {2};
  \node[nummarker] at (gpuproc.north west) {3};
  \node[nummarker] at (ksched.north west) {5};
  \node[nummarker] at (gpuhw.north west) {7};

  \end{tikzpicture}
  \vspace{2pt}
  \caption{GPU task scheduling architecture. Renderer processes submit GPU tasks through the browser's GPU process to the kernel GPU scheduler, which interleaves commands from all processes onto the shared GPU hardware.}
  \label{fig:gpu-architecture-benign}
\end{figure}

\autoref{fig:gpu-architecture-benign} shows a generic browser architecture and
illustrates how renderer processes communicate with the GPU.
The components are equivalent across browsers and operating systems, though
terminology differs. Without loss of generality, we adopt Chromium and Linux
terminology.
At a high level, the renderer process executes JavaScript code, which uses API
functions to create GPU tasks, such as WebGL (\circnum{1}).
The renderer process then sends these tasks to the GPU process via an IPC layer
(\circnum{2}), typically a shared-memory region.
The GPU Process (\circnum{3}) translates the OS-agnostic WebGL tasks into native
graphics API calls (D3D11 on Windows, Metal on macOS, OpenGL on Linux), then
into GPU-specific instructions.
Commands are usually batched to reduce syscall overhead at the kernel interface
(\circnum{4})~\cite{hagpuscheduling, chromiumcmdbuffer}. On Linux, Mesa submits
them via \texttt{ioctl} calls.
Inside the kernel, a dedicated driver (e.g., \texttt{amdgpu} in
Linux~\cite{amdgpudriver}) stores commands in ring buffers shared across all
processes (\circnum{5}) regardless of origin or privilege level.
Each GPU task typically includes a fence command instructing the GPU to write a
sequence number and signal the driver on completion.
The GPU driver notifies the GPU of new work through a mechanism such as a
doorbell or ring write-pointer register~\cite{wddmusermode} (\circnum{6}).
The GPU then executes the tasks in hardware (\circnum{7}).
Upon completion, the GPU writes the sequence number to shared memory and fires
an interrupt.

\subsection{GPU Architecture}
\label{ssec:gpu-architecture}

Modern GPUs contain multiple independent hardware engines, each with a
specialized purpose. The vast majority have exactly one \textit{graphics
engine}~\cite{nvidiamig}, the main component that processes GPU tasks.
These engines run concurrently with each other, but each can process only one
context at a time.
Each engine has a fixed number of \emph{ring buffers} holding the commands to be
executed on the hardware, regardless of how many command buffers are created
upstream. The GPU's internal scheduler chooses among them based on fairness and
priority.
As a result, GPU tasks that are isolated at higher abstraction levels ultimately
contend for the same fixed set of ring buffers within an engine.
This architecture provides a suitable resource for GPU contention: victim GPU
activity can delay attacker GPU tasks, and this delay
propagates back through the pipeline to the renderer.

\subsection{WebGL API}
\label{sec:background:webgl}

WebGL is a JavaScript API based on OpenGL ES for rendering 2D and 3D graphics
directly within the browser, without requiring additional
plugins~\cite{webgl2spec}.
It is widely supported across all major browsers and platforms, unlike
newer APIs such as WebGPU~\cite{drivebyattack, webgpuspy}.
Most WebGL API functions are non-blocking, allowing JavaScript programs to
continue submitting commands while previously submitted commands execute on
the GPU, thereby avoiding stalls due to IPC or GPU execution latency. 
One notable exception is \texttt{gl.finish}, which OpenGL specifies as a
blocking call~\cite{glfinish} that returns only after all previously submitted
GL commands have completed.
Despite the WebGL specification, browser implementations differ: Firefox
implements \texttt{gl.finish} as a blocking call, while Chromium and Safari
implement it as non-blocking.

\subsection{Timing Primitives in Browsers}
\label{sec:background:timing}

JavaScript's standard timing API, \texttt{performance.now()}, has its
resolution deliberately clamped by modern browsers to values coarser than
theoretically possible, since timing primitives are exploited in
microarchitectural attacks such as Spectre~\cite{spectre, chromehrtimers,
mdnperformancenow}.
Other indirect timing methods, such as using a \texttt{SharedArrayBuffer} as a
high-resolution counter, are also restricted~\cite{fantastictimers}.

An important exception arises when a page is served with COOP and COEP HTTP
headers~\cite{coepspec}, which place it in a cross-origin isolated context,
restoring high-resolution timers and re-enabling mechanisms such as
\texttt{SharedArrayBuffer}~\cite{mdnperformancenow}.
Since these headers are set by the page requiring high resolution, an attacker
can enable them on their own page without needing any control over the
victim's page, regaining high-resolution timing locally while interacting with
the victim across origins.
Note that our probing mechanism, \toolname{}, achieves reliable performance even
without such high-resolution timers (\autoref{sec:discussion:limitations}).

\section{Related Work}
\label{sec:related}

\noindent \textbf{GPU Side Channel Attacks.}
Naghibijouybari et al.~\cite{renderedinsecure} demonstrate GPU side channels for
website fingerprinting and keystroke timing through native CUDA and OpenCL APIs.
Lee et al.~\cite{gpumemleak}'s attack also assumes native code access, relying
on uninitialized GPU memory containing stale website textures to fingerprint
them.
Kim et al.~\cite{kim2026timeslice} demonstrate website and
DNN application fingerprinting via GPU time-slicing contention using native
OpenGL and CUDA. 
In contrast, our attack is entirely JavaScript-based and assumes much weaker
attacker capabilities, working across multiple browsers and GPUs.
Moreover, some of these attacks (e.g., Kim et al.~\cite{kim2026timeslice})
are incompatible with web-based attackers.

WebGPU-SPY~\cite{webgpuspy} and Giner et al.~\cite{drivebyattack} bring GPU
cache attacks to the browser via WebGPU compute shaders.
Our attack requires only WebGL, which is widely
available in all major browsers.
Wu et al.~\cite{renderingcontention} also use WebGL, but measure frame rendering
intervals.
In contrast, we probe the GPU command queue directly, achieving sampling rates
over two orders of magnitude higher.
UNIGL~\cite{renderedprivate} prevents WebGL-based device fingerprinting.
Gast et al.~\cite{gastscheduler} demonstrate a browser-based scheduler-contention
covert channel across Firefox instances, an orthogonal CPU-side contention
surface to the GPU pipeline we exploit.
Wang et al.~\cite{gpuzip} present browser-based pixel stealing via SVG filters,
exploiting software-transparent compression in GPUs.
While also JavaScript-based, they target pixel extraction rather than website
fingerprinting, and rely on compression artifacts rather than contention
timing.

More recently, Liu et al.~\cite{c3f} demonstrate a practical cross-browser covert channel exploiting GPU command-queue contention between cooperating pages. 
Their work establishes GPU command-queue contention as an exploitable shared resource in the browser. 
Our work builds on similar observation but investigates a different security implication: exploiting the GPU command queue contention to observe GPU activity generated by non-cooperating pages, enabling side-channel attacks against unwitting users.
The two works also employ different probing mechanisms. 
Liu et al. pair a lightweight draw operation with a blocking pixel readback, requiring a GPU round trip in every iteration. 
In contrast, \toolname combines a minimal GPU task, implemented using \texttt{gl.fenceSync}, with \texttt{gl.finish}. 
This approach achieves 3$\times$--10$\times$ higher sampling rates than Liu et al.'s probe on our test machines, providing finer-grained observations of GPU activity. 
We leverage this capability to demonstrate two practical side-channel attacks directly from the browser: video fingerprinting and website fingerprinting.

\noindent \textbf{Browser-based Side Channel Attacks.}
Oren et al.~\cite{spyinsandbox} demonstrate the first cache side-channel attack
from JavaScript, enabling website fingerprinting on Intel CPUs.
Using the now largely mitigated Prime+Probe technique, they evaluate exclusively
in a closed world setting with a small set of eight websites.
Genkin et al.~\cite{drivebycache} extract cryptographic keys via cache attacks
from portable web code (WebAssembly and PNaCl), broadening the reach of
browser-deliverable CPU cache side channels.
In contrast, our GPU-based technique remains unmitigated and demonstrates
applicability to real-world scenarios, as shown in \autoref{sec:evaluation}.
Shusterman et al.~\cite{robustwebsitefp} demonstrate website fingerprinting
through CPU cache occupancy in JavaScript, and PixelThief~\cite{pixelthief}
exploits CPU cache timing in SVG filter rendering to steal cross-origin pixels.
Both target CPU microarchitecture. We instead target GPU contention.
Vila and K\"opf~\cite{loophole} show that Chrome's shared event loops leak
timing information, targeting the I/O thread of the browser process and the main
thread of renderer processes.
We target an entirely different attack surface: GPU hardware.
Following Spectre~\cite{spectre}, browsers reduced timer precision and disabled
SharedArrayBuffer~\cite{siteisolation}. Our attack remains effective under these
mitigations, even with the clamped default timers
(\autoref{sec:discussion:limitations}).

\noindent \textbf{Comparison to Prior Works.}
\autoref{tab:comparison} summarizes and compares prior works that demonstrate
GPU contention for side-channel leakage based on threat model, attack vector,
sampling rate, and attack type.
\emph{\toolname{} is the first browser-based hardware side channel capable of
achieving reliable video fingerprinting}, and it also proves effective for website
fingerprinting.
Furthermore, \toolname{} operates entirely within JavaScript using WebGL, making
it widely applicable across browsers without requiring native code execution or
specialized APIs like WebGPU. 
\begin{table}[t]
\centering
\caption{Comparison with prior works demonstrating GPU contention. Threat Model: (J) JavaScript, (N) Native code. Attack Vector:
(GL) WebGL, (GP) WebGPU, (C/O) CUDA/OpenGL, (FR) Frame rendering.}
\label{tab:comparison}
\begin{threeparttable}
	\small
\begin{tabular}{@{}cccrc@{}}
\toprule
\multirow{2}{*}{\textbf{Works}} & 
\multirow{2}{*}{\shortstack[c]{\textbf{Threat}\\[2pt]\textbf{Model}}} &
\multirow{2}{*}{\shortstack[c]{\textbf{Attack}\\[2pt]\textbf{Vector}}} &
\multirow{2}{*}{\shortstack[c]{\textbf{Sampling}\\[2pt]\textbf{Rate (Hz)}}} &
\multirow{2}{*}{\shortstack[c]{\textbf{Attack}\\[2pt]\textbf{Types}}} \\
& & & & \\ 
\midrule
\rowcolor{tablerowgray}
\cite{renderedinsecure} & N & C/O & $\approx$1,000  & \footnotesize \faGlobe \, \faEyeSlash \\
\cite{renderingcontention} & J & FR & 10--60  & \footnotesize\faGlobe \, \faKeyboard \, \faEyeSlash \\
\rowcolor{tablerowgray}
\cite{webgpuspy} & J & GP & 50--170  & \footnotesize \faGlobe \\
\cite{drivebyattack} & J & GP & 5--67  & \footnotesize \faEyeSlash \\
\rowcolor{tablerowgray}
\cite{kim2026timeslice} & N & C/O & 400 & \footnotesize \faGlobe \\
\cite{c3f} & J & GL & 1,500--3,800\tnote{$\dagger$} & \footnotesize \faEyeSlash \\ \midrule
\textbf{Ours} & J & GL & 4,500--39,100\tnote{$\dagger$} & \footnotesize \faGlobe \, \faYoutube \\
\bottomrule
\end{tabular}
\begin{tablenotes}
\footnotesize
\item[$\dagger$] Both rates measured by us on $M_1$ - $M_4$ with an idle probe.
For~\cite{c3f} we implement the probe their paper specifies, since they report no rate.
\item \faGlobe\ = Website Fingerprinting, \faYoutube\ = Video Fingerprinting \\
\faKeyboard\ = History Sniffing, \faEyeSlash\ = Covert Channel
\end{tablenotes}
\end{threeparttable}
\end{table}

\section{Threat Model}
\label{sec:threat}

\noindent \textbf{Attacker Assumptions.}
We assume a web-based attacker that can force the victim to load a web page
containing a malicious JavaScript program, hereafter called the probe.
This can be achieved via known attacks, such as XSS~\cite{rodriguez2020cross}, or malicious
advertisements~\cite{huang2012clickjacking}.
The probe does not abuse any browser vulnerabilities (e.g., memory corruption)
and does not attempt to gain control of the underlying system (e.g., no remote
code execution).
Moreover, we assume the probe can only interact with JavaScript APIs common to
the majority of web browsers, such as WebGL.
To obtain the high-precision timing that our attack relies on, the attacker
serves its webpage with COOP and COEP headers~\cite{coepspec}.
All modern browsers accept these headers, and doing so does not imply a stronger
attacker in any way.
The attacker's goal is to achieve a high sampling rate by exploiting contention
on the GPU to leak information from other victim websites in the same browser
(cross-origin), or from other browsers (cross-application).
Additionally, we assume the probe may reside in a background tab rather than the
foreground, and our evaluation confirms it remains effective there
(\autoref{sec:evaluation:history}).
Finally, we assume the attacker profiles the victim device to build a local
machine with the same settings.
We consider this assumption realistic as current JS APIs already expose OS and
browser information.
Moreover, standard WebGL APIs~\cite{mdnwebgldebugrendererinfo} allow the extraction of the
victim GPU model.
Such profiling appears to remain practical in the wild: a recent campaign
reportedly profiled each visitor's device and then served a matching exploit
chain specifically for the detected GPU~\cite{androidauthoritygpu}.
This suggests that our threat model reflects a realistic exploitation scenario.

\noindent \textbf{Defender Assumptions.}
We assume that cross-origin policies in browsers and operating system process
isolation mechanisms are correctly implemented.
The attacker's website cannot directly access victim resources such as DOM
elements, as this would violate cross-origin policies.
Moreover, the defender implements common mitigations for restricting the
precision of timing API functions.
The victim visits websites that trigger GPU activity, such as pages with
animations, WebGL content, or GPU-accelerated rendering.

\noindent \textbf{Out of Scope Attacks.}
Our attack does not rely on microarchitectural features, such as shared caches
or branch predictors. 
Therefore, we do not assume any specific CPU or GPU architectures.
Instead, we exploit GPU contention rooted in common architectural
structures (e.g., ring buffers).
These structures are concurrently accessed to process GPU tasks from different
origins, producing measurable timing variations.

\section{\toolname{}}
\label{sec:attack}

\toolname{} is a probing mechanism that achieves a high sampling rate within
sandboxed JavaScript and works across all major browsers.
Our design is guided by how modern browsers expose and interact with the GPU
through WebGL.
We begin by studying the browser--GPU interaction to identify contention points
exploitable for cross-context interference (\autoref{ssec:contention-points}).
We then examine how these interactions are realized in practice by comparing the
WebGL~\cite{webgl2spec} and OpenGL~\cite{glfinish} specifications with the
implementations in Firefox, Chromium, and the Linux GPU driver
stack~\cite{amdgpudriver} (\autoref{ssec:webgl-implementation}).
Based on these observations, we introduce our probe (\autoref{ssec:probe}).

\subsection{Contention Points}
\label{ssec:contention-points}

GPU pipeline inspection reveals two major contention points that are common to
all modern browsers (\autoref{fig:gpu-architecture-benign}).

\noindent \textbf{GPU Process.} Since all renderer processes funnel their GPU work into
this single GPU process, malicious JavaScript programs can saturate this
resource to leak activities from other websites, breaking cross-origin
policies.

\noindent \textbf{GPU Driver.}
The ring buffers in the kernel driver store commands from different
processes, both the GPU Process and other user-space programs.
If the browser manages to measure the ring buffers, the malicious
JavaScript program can observe delays caused by GPU contention.

\begin{takeawaybox}
  Both the GPU process and the GPU driver expose shared resources that attackers
  can exploit to induce measurable contention, leaking activity from otherwise
  isolated processes and web pages.
\end{takeawaybox}

\begin{figure}[t]
  \centering
  \definecolor{attackerred}{HTML}{EF0107}
  \definecolor{victimblue}{HTML}{17365c}
  \begin{tikzpicture}[
    taskbox/.style={rectangle, draw, minimum width=0.4cm, minimum height=0.4cm},
    timeline/.style={rectangle, draw, thick, minimum width=4.3cm, minimum height=0.7cm, fill=gray!10}
  ]
    \node[timeline] (timeline) {};

    \node[taskbox, fill=attackerred!60] (probe1) at ([xshift=0.4cm, yshift=-0.35cm]timeline.north west) {};
    \node[taskbox, fill=victimblue!40] at ([xshift=0.9cm, yshift=-0.35cm]timeline.north west) {};
    \node[taskbox, fill=attackerred!60] (probe2) at ([xshift=1.4cm, yshift=-0.35cm]timeline.north west) {};
    \node[taskbox, fill=victimblue!40] at ([xshift=1.9cm, yshift=-0.35cm]timeline.north west) {};
    \node[taskbox, fill=victimblue!40] at ([xshift=2.4cm, yshift=-0.35cm]timeline.north west) {};
    \node[taskbox, fill=victimblue!40] at ([xshift=2.9cm, yshift=-0.35cm]timeline.north west) {};
    \node[taskbox, fill=victimblue!40] at ([xshift=3.4cm, yshift=-0.35cm]timeline.north west) {};
    \node[taskbox, fill=attackerred!60] (probe3) at ([xshift=3.9cm, yshift=-0.35cm]timeline.north west) {};

    \draw[thick] ([yshift=-0.05cm]probe1.south |- timeline.south) -- ([yshift=-0.2cm]probe1.south |- timeline.south) -- ([yshift=-0.2cm, xshift=-0.08cm]probe2.south |- timeline.south) -- ([yshift=-0.05cm, xshift=-0.08cm]probe2.south |- timeline.south);
    \node[font=\small] at ([yshift=-0.4cm]$(probe1.south |- timeline.south)!0.5!(probe2.south |- timeline.south)$) {$d_i$};

    \draw[thick] ([yshift=-0.05cm, xshift=0.08cm]probe2.south |- timeline.south) -- ([yshift=-0.2cm, xshift=0.08cm]probe2.south |- timeline.south) -- ([yshift=-0.2cm]probe3.south |- timeline.south) -- ([yshift=-0.05cm]probe3.south |- timeline.south);
    \node[font=\small] at ([yshift=-0.4cm]$(probe2.south |- timeline.south)!0.5!(probe3.south |- timeline.south)$) {$d_{i+1}$};

    \draw[<-, thick] (timeline.west) -- ++(-0.6,0) node[left, font=\small] {Browser};

    \draw[->, thick] (timeline.east) -- ++(0.6,0) node[right, font=\small] {GPU};

  \end{tikzpicture}
  \caption{The attacker interleaves their probe tasks (\protect\tikz
  \protect\node[rectangle, draw, fill={rgb,255:red,239;green,1;blue,7}, fill
  opacity=0.6, minimum width=0.22cm, minimum height=0.22cm] {};) with victim
  tasks (\protect\tikz \protect\node[rectangle, draw,
  fill={rgb,255:red,23;green,54;blue,92}, fill opacity=0.4, minimum
  width=0.22cm, minimum height=0.22cm] {};) in the shared GPU task queue,
  measuring the delay $d_i$ between consecutive invocations. The delay increases
  with the volume of victim activity.}
  \label{fig:attack-intuition}
\end{figure}

\subsection{WebGL Implementation}
\label{ssec:webgl-implementation}

\begin{figure}[t]
\centering
\textbf{Chromium}\\[0.5em]
\begin{minted}[fontsize=\scriptsize, linenos, numbers=left]{cpp}
// webgl_rendering_context_base.cc:3325
void WebGLRenderingContextBase::finish() {
  if (isContextLost())
  	return;
  ContextGL()->Flush();  // Intentionally a flush, not a finish.
}
\end{minted}

\vspace{0.8em}
\textbf{Firefox}\\[0.5em]
\begin{minted}[fontsize=\scriptsize, linenos, numbers=left]{cpp}
// WebGLContextGL.cpp:1513
void WebGLContext::Finish() {
  const FuncScope funcScope(*this, "finish");
  if (IsContextLost())
  	return;
  gl->fFinish();
  mCompletedFenceId = mNextFenceId;
  mNextFenceId += 1;
}
\end{minted}

\vspace{0.8em}
\textbf{Safari (WebKit + ANGLE)}\\[0.5em]
\begin{minted}[fontsize=\scriptsize, linenos=false]{cpp}
// WebGLRenderingContextBase.cpp (WebContent)
void WebGLRenderingContextBase::finish()
{
    if (isContextLost())
        return;
    protect(graphicsContextGL())->finish(); // async IPC
}
// GraphicsContextGLANGLE.cpp (GPU process)
void GraphicsContextGLANGLE::finish()
{
    if (!makeContextCurrent())
        return;

    GL_Finish();
}
\end{minted}

\caption{Chromium implements \texttt{gl.finish} as a non-blocking \texttt{Flush()}, whereas Firefox forwards it to the native blocking \texttt{glFinish()} via \texttt{fFinish()}. Safari (WebKit) dispatches \texttt{gl.finish} to the GPU process over an asynchronous IPC message, where ANGLE's \texttt{GL\_Finish()} runs, so the caller does not block; like Chromium, Safari relies on the resulting backpressure.}
\label{fig:glfinish-impl}
\end{figure}

The major difference observed is in the WebGL implementation of the
\texttt{gl.finish} function.
Firefox correctly implements \texttt{gl.finish} as per the WebGL
specification, meaning the API function blocks the caller's execution until the
GPU task terminates.
Conversely, Chromium and Safari implement the primitive asynchronously: \texttt{gl.finish}
returns without waiting for the GPU task to
complete.
\autoref{fig:glfinish-impl} shows the source code for all three
implementations: Firefox blocks via WebGL synchronization whereas
Chromium and Safari only block due to buffer saturation.
More precisely, Chromium implements the GPU Process
(\circnum{3}~in~\autoref{fig:gpu-architecture-benign}) with a command buffer
that collects all the GPU-related commands.

The different implementations across Firefox, Safari, and Chromium lead to two
distinct browser behaviors.
In Firefox, the \texttt{gl.finish} primitive can, in principle, be
used to inject controlled commands into the GPU queue.
For Chromium and Safari, we draw inspiration from port contention
mechanisms~\cite{portcontention}, in which a consumer overwhelms the producer's
capabilities to process information from a shared resource.
Translated to our scenario, when the command buffer is full, the JavaScript
program experiences a \emph{backpressure mechanism} caused by the function
\texttt{WaitForGetOffset} in Chromium~\cite{chromiumgpuscheduler}, and by analogous stream backpressure in Safari.
This backpressure forces WebGL API function calls to behave \emph{as if} they
are blocking, ultimately providing a usable primitive to measure GPU queue
status.

\begin{takeawaybox}
  Firefox, Chromium, and Safari expose different but complementary timing
  primitives.
  In Firefox, \texttt{gl.finish} blocks directly on GPU task
  completion per the WebGL specification.
  In Chromium and Safari, buffer saturation triggers a backpressure mechanism
  (\texttt{WaitForGetOffset} in Chromium) that makes WebGL calls block \emph{de facto}.
  Both behaviors yield a measurable timing signal tied to GPU queue status,
  enabling a high-frequency probe in each browser.
\end{takeawaybox}

\subsection{The Probe}
\label{ssec:probe}

Our goal is to create a JavaScript-based probe that measures GPU queue load to
infer victim activity at a high sampling rate. 
The probe should minimize its own GPU work. Otherwise, measurements would
reflect the probe's own contention rather than the victim's, raising
interference and lowering the sampling frequency.
Moreover, we want the probe to be compatible to all the major browsers (e.g.,
Chromium, Firefox, and Safari).
\autoref{fig:attack-intuition} showcases our final objective, where the
adversary injects probe tasks and measures the delay $d_i$ between
consecutive invocations.
By measuring the delay between probe tasks, the attacker can
indirectly observe the queue status and detect contention caused by victim GPU
activity.
Given the contention points described in \autoref{ssec:contention-points}, we
need a reliable browser-controllable mechanism to inject attacker tasks that is
compatible with the different WebGL implementations discussed in
\autoref{ssec:webgl-implementation}.

\noindent \textbf{Mechanism.}
While it comes naturally to follow the OpenGL specifications and employ
\texttt{gl.finish}, this solution would fail in Chromium and Safari due to their asynchronous
implementation of the primitive (\autoref{ssec:webgl-implementation}).
To overcome this challenge, we propose a probe that combines
\texttt{gl.finish} with a minimal GPU task, as shown in \autoref{lst:probe}.
We use \texttt{gl.fenceSync} as this task, but the probe never waits on or
queries the fence, so we expect other lightweight GPU commands to serve the same
purpose.
This mechanism has a dual effect: for browsers that adhere to OpenGL
specifications, \texttt{gl.finish} blocks until GPU completion, directly
yielding a clear signal. For browsers that do not adhere, the probe saturates the command buffer and the
signal arises from the backpressure mechanism described in \autoref{ssec:webgl-implementation} and
traced experimentally in \autoref{sec:causation}.

\begin{listing}[t]
\begin{minted}{javascript}
const gl = canvas.getContext('webgl2');
let i = 0;
while (elapsed < duration) {
  const start = performance.now();
  const sync = gl.fenceSync(
    gl.SYNC_GPU_COMMANDS_COMPLETE, 0);
  gl.finish();
  const end = performance.now();
  timestamps[i] = end;
  durations[i++] = end - start;
  gl.deleteSync(sync);
  elapsed = performance.now() - startTime;
}
\end{minted}
\caption{Core GPU timing probe. Each iteration creates a fence sync object and calls \texttt{gl.finish}, recording both timestamp and duration.}
\label{lst:probe}
\end{listing}

\noindent \textbf{Attacker's View.}
From the attacker's perspective, when the probe is executed without contention,
the measured signal consists of small, constant intervals.
However, when another origin submits GPU tasks, those tasks compete for shared
GPU hardware resources, causing measurably increased execution durations for the
attacker.

\begin{figure}[t]
    \centering
    \vspace{4pt}
    \def\svgwidth{\columnwidth}
    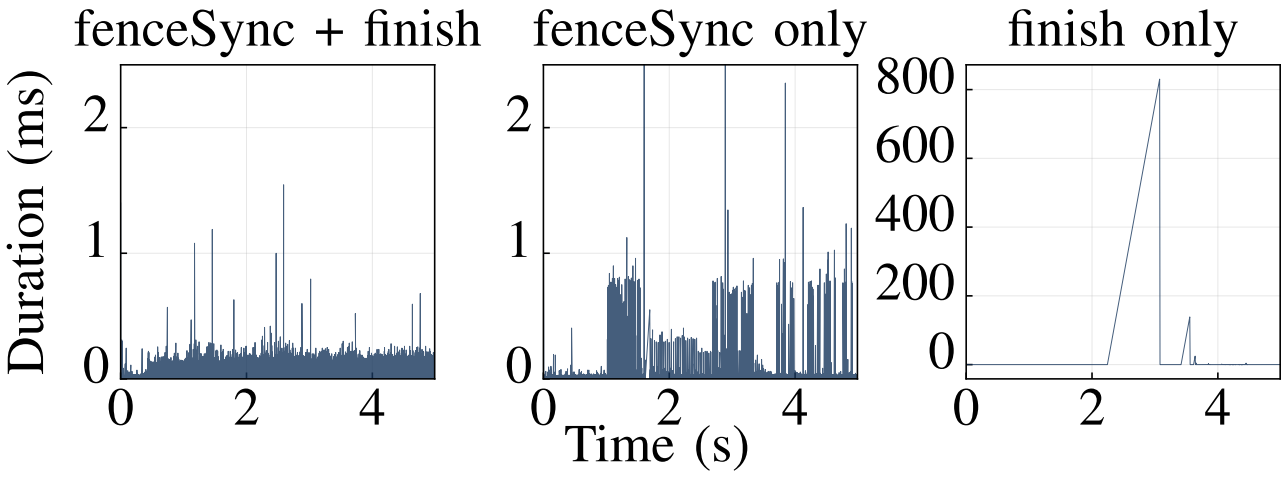
    \vspace{2pt}
    \caption{Comparison of raw traces obtained while idling with different probe designs. Left: full design with both fenceSync and finish. Middle: fenceSync only (without finish). Right: finish only (without fenceSync) shows instability due to Chromium's non-blocking implementation.}
    \label{fig:design_justification}
\end{figure}

\noindent \textbf{Validation.}
To validate our design, we study the effect of alternative designs where only
\texttt{gl.fenceSync} and \texttt{gl.finish} are used in isolation.
\autoref{fig:design_justification} shows the idle signal of the three designs in
Chromium, without a victim.
When only \texttt{gl.finish} is used in Chromium, \texttt{Flush} returns
immediately because no GPU work is queued, so the probe has no queued work whose
delay it could measure, and the idle trace is unstable (right panel).
When only \texttt{gl.fenceSync} is used, commands accumulate in the buffer
without a flush, causing unpredictable latency spikes (middle panel).
Combining both primitives yields a stable idle baseline (left panel).

\noindent \textbf{Probe Efficiency.}
Unlike Liu et al.~\cite{c3f}, whose probe incurs a blocking pixel readback in every iteration, \toolname uses a fence as its minimal GPU task without ever waiting on or querying it, and does not require pixel readback. 
This avoids the overhead of transferring pixel data back to the CPU and, in browsers with asynchronous \texttt{gl.finish} semantics, eliminates the need to wait for individual GPU task completions. 
Instead, the probe exploits command-buffer backpressure to observe contention.

 \noindent
\textbf{Probe Characterization.}
On a Linux laptop (\M{1} in \autoref{tab:machines}), the probe achieves a median
idle sampling rate of \ProbeRateIdle~kHz (95\% CI: [23.9, 24.0]~kHz,
bootstrapped from 10 traces collected for this measurement) with a median
measurement duration of \ProbeDurIdle~$\mu$s (95\% CI: [32, 36]~$\mu$s).
Under load, the probe achieves a median sampling rate of \ProbeRateLoad~kHz (95\% CI:
[\ProbeRateLoad, 24.4]~kHz, bootstrapped from 3000 website fingerprinting traces on $M_1$ as
detailed in \autoref{sec:evaluation:fingerprinting}) with a median measurement
duration of \ProbeDurLoad~$\mu$s (95\% CI: [34.5, 34.7]~$\mu$s).
Both figures are averaged over a full trace and therefore include the unconstrained phase before
the command buffer saturates. The settled rate that carries the victim signal is
lower, and we quantify it below.
This represents a sampling rate more than two orders of magnitude higher than
prior work limited to display refresh rates of
10--60~\si{\hertz}~\cite{renderingcontention}.

 \noindent
\textbf{Command Buffer Saturation.}
For Chromium, the probe relies on the command buffer backpressure described above.
However, the backpressure only manifests once the command buffer becomes
saturated and the renderer process remains in idle.
To validate and quantify this mechanism, we measure the command buffer fill and
drain rate.
We measure \PFTraceDur~seconds with \toolname{} on \M{1}, without a victim, and identify the exact point in time at which the command buffer saturates using Chromium's \texttt{WaitForAvailableEntries1} trace event~\cite{chromiumcmdbuffer}.
Repeating this experiment \PFRuns~times, the command buffer saturates after \PFSat\,ms ($\pm\PFSatSD$), with a fill rate of \PFPre\,kHz and a drain rate of \PFPost\,kHz.
Because we submit $\PFRatio\times$ faster than the GPU process consumes, we achieve the desired backpressure effect, validating our design.
Since the probe advances only as fast as the GPU process drains the buffer, this
drain rate is the steady-state sampling rate of the probe on Chromium.
The \ProbeRateIdle~kHz reported above is the average over a whole trace, which
combines the short fill phase with this steady state.

\begin{takeawaybox}
  Combining a minimal GPU task (here \texttt{gl.fenceSync}) with \texttt{gl.finish} yields a stable,
  high-frequency GPU contention probe that works across all major browsers.
  By avoiding animation frames entirely, \toolname{} is decoupled from display
  refresh rates, achieving sampling rates of \SI{\RateLo}{\kilo\hertz} to \SI{\RateHi}{\kilo\hertz} across the tested machines.
\end{takeawaybox}

\section{Causation Analysis}
\label{sec:causation}

\begin{figure*}[t]
    \centering
    \includegraphics[width=\textwidth]{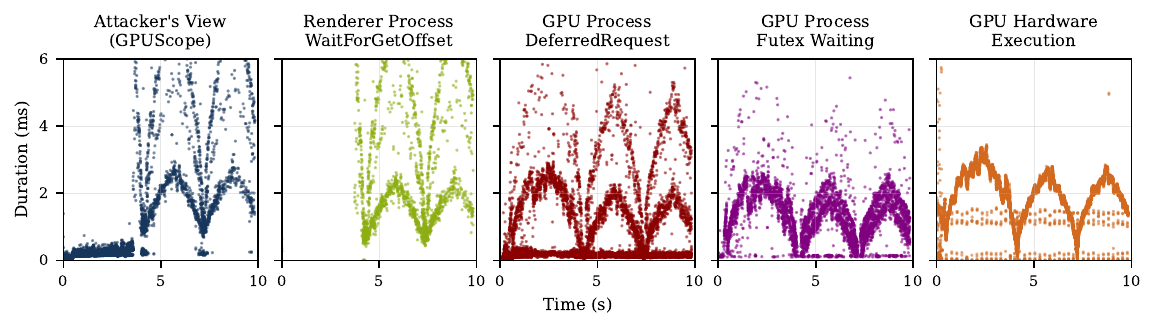}
    \caption{Timing measurements at five stages of Chromium's GPU pipeline on Linux. The triangle wave pattern appears at every stage, from the attacker's view (left) to GPU hardware execution (right). The attacker's view shows it only after about \SI{4}{\second} because the tracing used here delays command-buffer saturation (\autoref{sec:causation:results}).}
    \label{fig:root_cause}
\end{figure*}

This section illustrates a set of experiments to analyze the signal observed by
the probe described in \autoref{ssec:probe}.
We conduct one experiment with a controlled web page
(\autoref{sec:causation:results}) and one with real websites
(\autoref{sec:real-world-causation}).
Then, we assess the impact of CPU load (\autoref{sec:causation:cpu}).

All the experiments are conducted on an instrumented Chromium (141.0.7389.0) GPU
pipeline on Linux (kernel 6.12.13) using ftrace for kernel-level syscalls and
fence signals, and Perfetto~\cite{perfetto} for browser-internal
events.\footnote{Perfetto is accessible via \texttt{chrome://tracing} and can be
configured to record different types of events, such as those from the
\texttt{gpu} category in our case, thereby capturing command buffer saturation
and GPU task execution.}
The tested machine is a Linux (ThinkPad E16) equipped with Radeon 680M (\M{1} in
\autoref{tab:machines}).

\subsection{Controlled Experiment}
\label{sec:causation:results}

The experimental setup consists of an attacker probing with \toolname in one tab
and a crafted victim webpage in another.
The victim webpage ramps shader complexity from 1 to 100 loop iterations and
back down (10 repetitions per level), producing a triangle-shaped wave.
We use this synthetic workload rather than a real website because it provides a
ground-truth pattern.
Additionally, we analyze real websites in \autoref{sec:real-world-causation},
where we find a positive median correlation between our signal and GPU-process
task durations.

\autoref{fig:root_cause} visualizes the results. 
The triangle wave is visible at every stage.
Because the victim pattern is controlled, we can rule out the possibility of an external factor influencing both \toolname and victim webpage in the same way, producing a spurious correlation.

\noindent \textbf{Attacker's View (\toolname).} The leftmost panel is the
probe's own timing. The remaining four show the corresponding internal state,
from the renderer process down to GPU hardware.
The triangle wave is visible in the attacker's view, but only from $\sim$4\,s
onward: the first triangle, already visible internally, is invisible to the
attacker because command-buffer backpressure has not yet arisen.
Notably, this delay is an artifact of the instrumentation used in this
experiment.
With kernel and browser tracing active, the probe submits commands far more
slowly, so the command buffer takes seconds to saturate.
Without this instrumentation, the buffer saturates after only \PFSat\,ms on
\M{1}, roughly a tenth of the delay observed here (\autoref{ssec:probe}).
The experiments in \autoref{sec:evaluation} run without any tracing, so
backpressure is established early in their \SI{5}{\second} and
\SI{30}{\second} traces.

\noindent \textbf{Renderer Process: WaitForGetOffset.}
Using Perfetto, we trace the synchronous Mojo IPC call
\texttt{CommandBufferProxyImpl::\allowbreak WaitForGetOffsetInRange},\footnote{Mojo is
Chromium's IPC framework that enables message-based communication between
sandboxed browser processes.} which blocks the renderer once the command buffer
is full.
The attacker's view begins tracking victim activity once these events
appear, consistent with the backpressure mechanism identified above
(\autoref{ssec:webgl-implementation}).

\noindent \textbf{GPU Process: ExecuteDeferredRequest.}
We trace \texttt{GpuChannel::ExecuteDeferredRequest}, which runs on the GPU process main thread and calls into Mesa\footnote{On Linux, Chromium uses Mesa as its user-space graphics stack to interface with GPU drivers.} to execute batched GL commands.
This trace mirrors the attacker's view but also shows the triangle pattern during the pre-saturation period the attacker misses.

\noindent \textbf{GPU Process: Futex Waiting.} Using ftrace, we capture
\texttt{sys\_futex} calls on the GPU process main thread: when Mesa's
\texttt{amdgpu\_cs\_sync\_flush()} runs, the main thread blocks on a futex while
the submission thread (cs0) processes the request. The triangle pattern remains
visible here.
However, the signal produces a reduced amplitude caused by the GPU hardware
execution (explained in ``Reduced Amplitude'' paragraph).

\noindent \textbf{GPU Hardware: Execution Time.} We measure true GPU execution
time from kernel fence signals, where \texttt{drm\_sched} marks dispatch and
\texttt{amdgpu} marks completion.
The triangle wave persists at this final stage, confirming that victim shader
complexity directly determines GPU execution time, and the same pattern is observable at every stage above, up to sandboxed
JavaScript.

\noindent \textbf{Reduced Amplitude.}
Two patterns in \autoref{fig:root_cause} merit explanation.
First, the futex wait times can be shorter than GPU hardware execution times.
This occurs because Mesa's command submission thread signals completion
immediately after submitting to the kernel, not after GPU completion.
GPU execution time only propagates into the futex when buffer exhaustion forces
the submission thread to wait for previous work.
Second, faint harmonics appear at approximately twice and three times the height
of the main triangle wave, most visible in the first three panels (attacker's
view, \texttt{WaitForGetOffset}, and \texttt{ExecuteDeferredRequest}). 
These arise because scheduling occurs at multiple levels: the browser's task
scheduler, the OS scheduler, and the GPU hardware scheduler.
There is no guarantee that exactly one attacker GPU task executes after each
victim task.
When two victim jobs execute before the next attacker probe completes, the
attacker observes roughly twice the delay.

\subsection{Real-world Experiment}
\label{sec:real-world-causation}
The aim of this experiment is to quantify the GPU execution time in the
browser's GPU process while processing real websites.
We collect 1000 traces from the top-100 most visited websites from
Similarweb~\cite{similarwebtop100} and measure \texttt{ExecuteDeferredRequest}
(see \autoref{fig:root_cause}).
We consider \texttt{ExecuteDeferredRequest} as the most faithful measurement as
it is the linking point between renderer process and GPU.
For each of the 1000 traces, we remove the part of the time series before the
command buffer becomes full and apply 50ms time binning with p90 task duration
per bin.
Then, we calculate a median correlation score of $\CausR$ across all traces. 
We observe a low correlation for websites with few GPU tasks and high for
websites that trigger many GPU tasks.

\begin{figure}[t]
    \centering
    \input{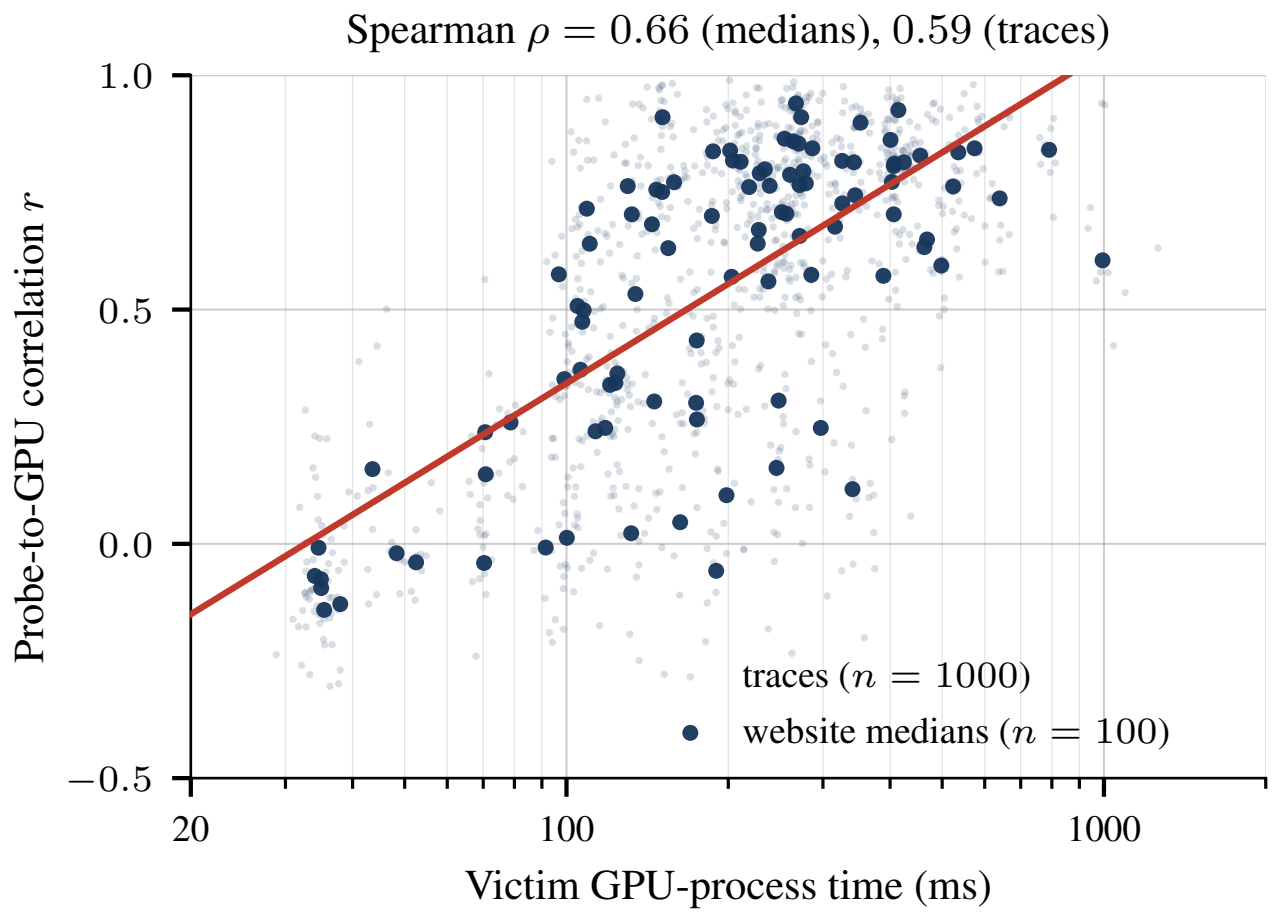}
    \caption{Correlation between the \toolname probe signal and
    \texttt{ExecuteDeferredRequest} duration, plotted against the GPU-process
    time the victim renderer consumes during the same trace. The more GPU
    activity the victim website produces, the more \toolname{} tends to track
    the GPU process. The $x$ axis is logarithmic. The smallest value is
    \SI{29}{\milli\second}.}
    \label{fig:causation_activity}
\end{figure}

To rule out spurious correlation, we repeat the process while pairing each
\toolname trace with the GPU process trace of a different website, yielding a
median correlation score of only $\CausNull$.
None of \CausPermN~such random pairings reaches the observed median (permutation
$p = \CausPermP$), and $\CausAboveNull\%$ of the true pairings exceed the 95th
percentile of the null distribution ($\CausNullP$).
\autoref{fig:causation_activity} relates this correlation to the GPU-process
time the victim consumes: it rises with victim GPU activity (Spearman
$\rho=\CausRhoSite$ across the \CausSites~websites, $\rho=\CausRhoTrace$ across
all \CausTraces~traces), and the websites with a negative median are those that
keep the GPU almost idle.
Therefore, we conclude that the signal observed by our probe correlates with the
GPU activities triggered by websites.

\begin{figure}[t]
    \centering
    \includegraphics[width=\columnwidth]{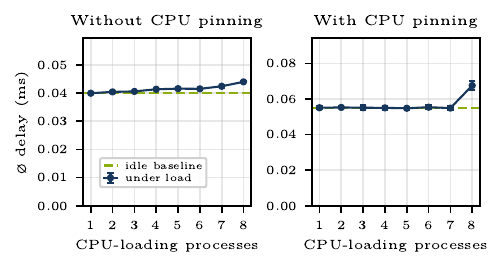}
    \caption{Influence of increasing CPU load on \toolname{}. Each CPU-loading process is one
    instance of \texttt{yes} writing to \texttt{/dev/null}, which saturates a single core.}
    \label{fig:cpu_pinning_dose}
\end{figure}

\subsection{Controlling for CPU Contention}
\label{sec:causation:cpu}

This section showcases two experiments that measure the effect of the CPU load
on the signal observed by our probe.
To control the CPU load, we use CPU-intensive processes that are sequentially
added to the test machine and pinned to each of its \emph{eight} physical cores.
As a CPU-intensive load, we rely on \texttt{yes > /dev/null} given its
simplicity and effectiveness.

\autoref{fig:cpu_pinning_dose} illustrates the two scenarios.
In the first experiment (left plot), we do not pin the browser's processes and
leave the task scheduler to balance the load.
This experiment reflects a realistic scenario and shows the mean probe
delay rising steadily to \CpuFreeEight$\times$ the idle baseline as the number
of other processes increases.
In the second experiment (right plot), instead, we pin the browser's processes
to a single physical core.
The second experiment shows that CPU core scheduling is the determining
factor for probe slowdown: the probe delay remains stable for $n \leq 7$.
Conversely, the noise appears at $n = 8$ (\CpuPinEight$\times$), where the last
process is placed on the logical sibling of the browser's core, confirming that
\toolname{} is sufficiently sensitive to detect CPU pressure.
In conclusion, although \toolname{} is partially affected by CPU core
scheduling, the effect is bounded at \CpuFreeEight$\times$ under full saturation
of every core, while remaining well below the victim-induced signal in \autoref{fig:root_cause}.
Finally, the noise vanishes once the browser is given a dedicated core.

\section{Case Studies}
\label{sec:evaluation}

To assess the potential of \toolname, we describe two case studies that
represent practical attacks: video fingerprinting
(\autoref{sec:evaluation:video}) and website fingerprinting
(\autoref{sec:evaluation:fingerprinting}).
We additionally include an exploratory history-inference prototype
(\autoref{sec:evaluation:history}).
For our attacks, we discuss controlled experiments that illustrate the maximum
performance of \toolname, as well as more realistic scenarios aimed at stressing
the robustness of our probes.
Later in \autoref{sec:evaluation:ablation}, we discuss an ablation study
regarding the impact of sampling rate to our attack, while
\autoref{sec:discussion:limitations} shows that current timing restrictions are
insufficient for effectively mitigating the leakage.

\noindent \textbf{Experimental Setup.}
\autoref{tab:machines} summarizes the four machines used to conduct our
experiments.
The selected machines represent major hardware configurations with discrete and
integrated GPUs, running major operating systems (Windows, macOS, and Linux) and
web browsers (Chrome~139, Safari~18, and Firefox~128).
To facilitate testing, we implement an evaluation framework that automates
browser interaction and data collection and is based on Selenium
(version~4.35.0).
Our evaluation framework is released as part of our artifact to facilitate
reproducibility of the results.

\begin{table}[t]
\centering
\caption{Test machines used for evaluation.}
\label{tab:machines}
\small
\begin{tabular}{llll}
\toprule
\textbf{ID} & \textbf{System} & \textbf{GPU} & \textbf{Browser} \\
\midrule
\M{1} & Linux (ThinkPad E16) & Radeon 680M & Chrome 139 \\
\rowcolor{tablerowgray}
\M{2} & macOS (MacBook Pro) & Apple M1 & Safari 18 \\
\M{3} & Windows (Desktop) & GT 710 & Firefox 128 \\
\rowcolor{tablerowgray}
\M{4} & Windows (Desktop) & RTX 3060 & Firefox 128 \\
\bottomrule
\end{tabular}
\end{table}

\noindent \textbf{Raw Traces.}
Each trace consists of timestamps and corresponding delay measurements collected by \toolname.
The victim activity runs in a separate browser context while the attacker context measures.
After each measurement, the browser is restarted to prevent cache effects from introducing noise.
Traces are 30 seconds for video fingerprinting, and five seconds for website fingerprinting and the history-inference prototype.

\noindent \textbf{Windowed Statistics.}
We divide each trace into $N$ equal-sized temporal windows and compute eight statistical features directly on the raw delay values within each window: mean, standard deviation, minimum, maximum, median, 25th percentile, 75th percentile, and mean derivative.
This yields $N \times 8$ features per trace.
The best value of $N$ ($N \in \{5, 10, 15, 20, 25, 30, 50\}$) is determined via
hyperparameter tuning using a grid search on the validation set.

\noindent \textbf{Random Forest.}
For the classification model, we choose a random forest classifier because of its good accuracy and explainability properties.
The number of estimators ($\{500, 700, 900, 1100\}$) and the number of windows
$N$ compose the hyperparameter space.
We train a random forest classifier, performing grid search over both hyperparameters.
The best configuration is selected based on validation set accuracy.

\noindent \textbf{Classification}
The model outputs class probabilities, which we use to compute top-1, top-5,
and top-10 accuracy on a held-out test set.
Since all classes have equal representation in our test sets, accuracy is an appropriate evaluation metric.

\subsection{Video Fingerprinting}
\label{sec:evaluation:video}

\begin{table}[t]
\centering
\caption{Video fingerprinting top-1 accuracy on 50 of the most viewed YouTube music videos. \sider rows apply the rendering-contention primitive of~\cite{renderingcontention} on identical hardware, videos, and classifier.}
\label{tab:video}
\small
\begin{tabular}{llrrr}
\toprule
\textbf{Tool} & \textbf{Machine} & \textbf{30s} & \textbf{10s} & \textbf{5s} \\
\midrule
\toolname & \M{1} & \textbf{\VFPMOneThirty\%} & \textbf{\VFPMOneTen\%} & \textbf{\VFPMOneFive\%} \\
\rowcolor{tablerowgray}
\toolname & \M{2} & \textbf{\VFPMTwoThirty\%} & \textbf{\VFPMTwoTen\%} & \textbf{\VFPMTwoFive\%} \\
\toolname & \M{3} & \textbf{\VFPMThreeThirty\%} & \textbf{\VFPMThreeTen\%} & \textbf{\VFPMThreeFive\%} \\
\rowcolor{tablerowgray}
\toolname & \M{4} & \textbf{\VFPMFourThirty\%} & \textbf{\VFPMFourTen\%} & \textbf{\VFPMFourFive\%} \\
\midrule
\sider & \M{1} & \SIDERMOneThirty\% & \SIDERMOneTen\% & \SIDERMOneFive\% \\
\rowcolor{tablerowgray}
\sider & \M{2} & \SIDERMTwoThirty\% & \SIDERMTwoTen\% & \SIDERMTwoFive\% \\
\sider & \M{3} & \SIDERMThreeThirty\% & \SIDERMThreeTen\% & \SIDERMThreeFive\% \\
\rowcolor{tablerowgray}
\sider & \M{4} & \SIDERMFourThirty\% & \SIDERMFourTen\% & \SIDERMFourFive\% \\
\bottomrule
\end{tabular}
\end{table}

\begin{table}[t]
\centering
\caption{Video fingerprinting top-1 accuracy on a 10-video subset (random baseline $10\%$). Provided as an ablation to the 50-video setup. The per-cell test set is small (30 samples), so individual entries should be interpreted with that caveat.}
\label{tab:video10}
\small
\begin{tabular}{llrrr}
\toprule
\textbf{Tool} & \textbf{Machine} & \textbf{30s} & \textbf{10s} & \textbf{5s} \\
\midrule
\toolname & \M{1} & \textbf{\VFPtenMOneThirty\%} & \textbf{\VFPtenMOneTen\%} & \textbf{\VFPtenMOneFive\%} \\
\rowcolor{tablerowgray}
\toolname & \M{2} & \textbf{\VFPtenMTwoThirty\%} & \textbf{\VFPtenMTwoTen\%} & \textbf{\VFPtenMTwoFive\%} \\
\toolname & \M{3} & \textbf{\VFPtenMThreeThirty\%} & \textbf{\VFPtenMThreeTen\%} & \textbf{\VFPtenMThreeFive\%} \\
\rowcolor{tablerowgray}
\toolname & \M{4} & \textbf{\VFPtenMFourThirty\%} & \textbf{\VFPtenMFourTen\%} & \textbf{\VFPtenMFourFive\%} \\
\midrule
\sider & \M{1} & \SIDERtenMOneThirty\% & \SIDERtenMOneTen\% & \SIDERtenMOneFive\% \\
\rowcolor{tablerowgray}
\sider & \M{2} & \SIDERtenMTwoThirty\% & \SIDERtenMTwoTen\% & \SIDERtenMTwoFive\% \\
\sider & \M{3} & \SIDERtenMThreeThirty\% & \SIDERtenMThreeTen\% & \SIDERtenMThreeFive\% \\
\rowcolor{tablerowgray}
\sider & \M{4} & \SIDERtenMFourThirty\% & \SIDERtenMFourTen\% & \SIDERtenMFourFive\% \\
\bottomrule
\end{tabular}
\end{table}

Video fingerprinting is a recent attack that allows an attacker to recognize
which video is playing in a browser context~\cite{snailload}.
This attack can be used as a surveillance mechanism to detect banned content
being shown in the victim's browser, even if a VPN is used.
Following prior work on video fingerprinting~\cite{snailload}, we select 50
of the most viewed YouTube music videos~\cite{kworbtopvideos} and collect 30
traces lasting 30 seconds each.
We played all videos automatically using the Selenium framework.
We split the data into 20 training, 7 validation, and 3 test samples per video.
\autoref{tab:video} summarizes the video fingerprinting results, with 50
classes, and $2\%$ as a random baseline.
At 30 seconds, \M{1} achieves the highest accuracy at $\VFPMOneThirty\%$, followed by \M{2} at $\VFPMTwoThirty\%$ and \M{4} at $\VFPMFourThirty\%$.
\M{3}, which uses a low-end discrete GPU, attains the lowest accuracy ($\VFPMThreeThirty\%$).
Sampling rate alone does not explain this gap (cf.\ \autoref{sec:evaluation:ablation}): for \M{3} and \M{4} we observe around \SI{4.6}{\kilo\hertz} and
\SI{4.5}{\kilo\hertz} respectively, while \M{1} and \M{2} reach
\SI{24.5}{\kilo\hertz} and \SI{39.1}{\kilo\hertz}.
In general, as trace duration decreases, accuracy degrades across all machines.
At just 5 seconds, accuracy drops to $\VFPMOneFive\%$--$\VFPMTwoFive\%$, indicating that longer
observation windows are needed for reliable video identification.

\noindent \textbf{Background Noise.}
We evaluate video fingerprinting under realistic browsing scenarios with
multiple simultaneously open tabs.
Chang et al.\ report that users have a median of eight open
tabs~\cite{chang2021tab}, each introducing background GPU activity that may
interfere with the side channel.
To emulate this setting, we open eight tabs in total: one victim tab, one
attacker tab, and six additional tabs loading randomly selected websites during
each measurement.
We use this same background-noise setup across both case studies.
\autoref{tab:video_combined} reports the results for video fingerprinting.
The attack remains well above the $2\%$ random baseline on every machine: top-1
accuracy ranges from \VFPBGMThreeTopOne\% (\M{3}) to \VFPBGMTwoTopOne\% (\M{2}).

\begin{figure}[t]
\centering
\includegraphics[width=0.8\columnwidth]{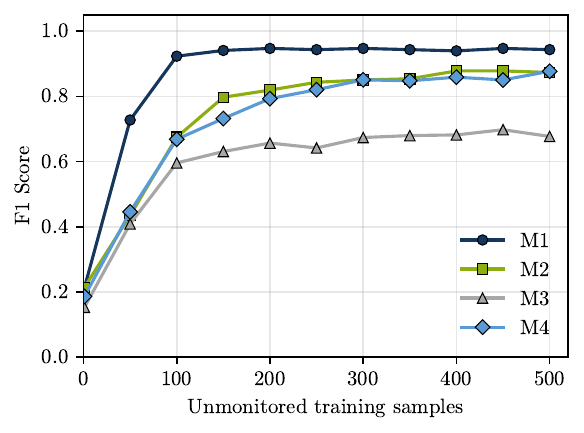}
\caption{Open world video fingerprinting F1 score as a function of unmonitored training samples. Testing is performed on a fixed set of 1000 unmonitored videos.}
\label{fig:openworld_video-f1}
\end{figure}

\noindent \textbf{Open World Evaluation.}
We repeat the open-world evaluation for video fingerprinting following the same
methodology as for website fingerprinting
(\autoref{sec:evaluation:fingerprinting}), using as unmonitored videos the 1500
additional music videos from the same list~\cite{kworbtopvideos}, disjoint from
the 50 monitored ones.
\autoref{tab:video_combined} reports precision, recall, and false positive rate
at 500 unmonitored training samples, and \autoref{fig:openworld_video-f1} shows
F1 as a function of the unmonitored training samples.
The classifier maintains high precision (\OWVMThreePrecision--\OWVMOnePrecision\%)
and low false positive rates ($\leq$\OWVMThreeFPR\%) across all machines, with F1
converging around 300 training samples.
Consistent with the closed-world results, \M{3} (GT 710) is the weakest.

\noindent \textbf{Leakage Characterization.}
To better understand why the 50 videos are distinguishable for an ML classifier, we investigate which parts of the signal are most discriminative.
We split each 30 second trace into six non-overlapping five-second parts and for each part, we rerun the entire classification pipeline, including training and hyperparameter optimization.
\begin{figure}[t]
    \centering
    \includegraphics[width=0.95\columnwidth]{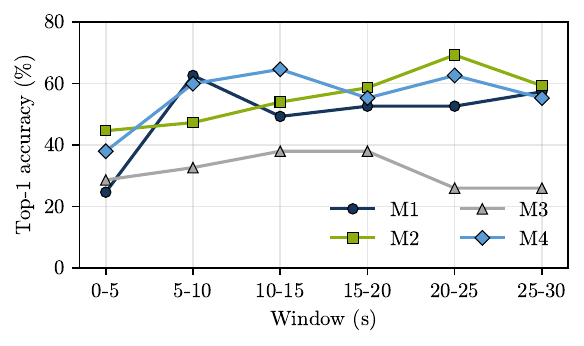}
    \caption{Top-1 accuracy of the \toolname{} video fingerprinting classifier on each non-overlapping five-second window of the 30~s trace, for the four test machines (50 classes, $2\%$ random baseline).}
    \label{fig:sliding_window_video_fp}
\end{figure}
The results shown in \autoref{fig:sliding_window_video_fp} indicate that the page-load phase is not the dominant signal source: on \M{1}, \M{2}, and \M{4}, the 0--5\,s window is the lowest-accuracy window, with later playback windows yielding higher accuracy.

\begin{table}[t]
\centering
\caption{Video fingerprinting accuracy with six background tabs (30\,s traces),
and open world video fingerprinting results. $M_i$ indicates the machine
tested.}
\label{tab:video_combined}
\small
\begin{tabular}{lrrrrrr}
\toprule
\multirow{2}{*}{\textbf{$M_i$}} & \multicolumn{3}{c}{\textbf{Background Tabs}} & \multicolumn{3}{c}{\textbf{Open World}} \\
\cmidrule(lr){2-4} \cmidrule(lr){5-7}
& \textbf{Top-1} & \textbf{Top-5} & \textbf{Top-10} & \textbf{Prec.} & \textbf{Recall} & \textbf{FPR} \\
\midrule
\M{1} & \VFPBGMOneTopOne\% & \VFPBGMOneTopFive\% & \VFPBGMOneTopTen\% & \OWVMOnePrecision\% & \OWVMOneRecall\% & \OWVMOneFPR\% \\
\rowcolor{tablerowgray}
\M{2} & \VFPBGMTwoTopOne\% & \VFPBGMTwoTopFive\% & \VFPBGMTwoTopTen\% & \OWVMTwoPrecision\% & \OWVMTwoRecall\% & \OWVMTwoFPR\% \\
\M{3} & \VFPBGMThreeTopOne\% & \VFPBGMThreeTopFive\% & \VFPBGMThreeTopTen\% & \OWVMThreePrecision\% & \OWVMThreeRecall\% & \OWVMThreeFPR\% \\
\rowcolor{tablerowgray}
\M{4} & \VFPBGMFourTopOne\% & \VFPBGMFourTopFive\% & \VFPBGMFourTopTen\% & \OWVMFourPrecision\% & \OWVMFourRecall\% & \OWVMFourFPR\% \\
\bottomrule
\end{tabular}
\end{table}

\noindent \textbf{Comparison with rendering contention.}
To the best of our knowledge, \sider~\cite{renderingcontention} is the only prior side-channel attack that leverages non-microarchitectural GPU features under a purely JavaScript-based attacker model.
It measures the rendering time between consecutive frames using a WebGL-based aquarium animation.
The resulting signal is fundamentally constrained by the browser's refresh rate and is influenced by several factors at once: CPU, GPU, and screen-buffer contention.
In contrast, \toolname{} isolates GPU contention by flooding the GPU command queue until backpressure produces a measurable signal, yielding a single, GPU-bound observable at substantially higher temporal resolution.
We obtained \sider{}'s public artifact~\cite{siderartifact} and used the latest version available at the time of evaluation (commit \texttt{27be175}).
For a fair comparison, we ran both attacks through the same classifier so that the comparison reflects signal quality rather than classifier efficacy.
The \sider rows of \autoref{tab:video} and \autoref{tab:video10} report the resulting accuracies.
On the 50-video setup, \toolname{} outperforms \sider by $\SIDERgapThirty$~pp at 30\,s, $\SIDERgapTen$~pp at 10\,s, and $\SIDERgapFive$~pp at 5\,s, averaged across the tested machines.
Because the only difference between the two configurations is the probing mechanism, we attribute this gap to \toolname{}'s probe, which samples two orders of magnitude faster (cf.\ \autoref{sec:attack}).

\subsection{Website Fingerprinting}
\label{sec:evaluation:fingerprinting}

Website fingerprinting is a well-studied attack in which an adversary seeks to
identify which website a user is visiting based on metadata such as network
traffic patterns or microarchitectural side channels~\cite{panchenko2016website,
sirinam2018deep, robustwebsitefp, rimmer2017automated, yan2018feature}. 
We use the website fingerprinting attack to evaluate the effectiveness of
\toolname under three scenarios: closed world, open world, and cross-browser
evaluation.
We note that the malicious website hosting the probe does not necessarily need
to be under complete control of the attacker.
The attacker only needs to be able to inject the JavaScript-based probe code
(\autoref{lst:probe}) into a website that the victim visits, which can be
achieved through various means: embedded advertisements, third-party scripts,
Cross Site Scripting (XSS) vulnerabilities, or compromised
content delivery networks.

\noindent \textbf{Closed World Evaluation.}
In the closed world setting, the victim visits one of a fixed set of monitored
websites, and we use the top 100 most frequently visited sites according to Similarweb~\cite{similarwebtop100}.
For each website, we collect 30 independent traces.
We split the data into 20 training, 7 validation, and 3 test samples per website.
\autoref{tab:fingerprinting_combined} summarizes the closed world website fingerprinting results across all four test machines.

\begin{table}[t]
\centering
\caption{Closed world website fingerprinting accuracy (100 websites), without
 and with six background tabs open. $M_i$ indicates the machine tested.}
\label{tab:fingerprinting_combined}
\small
\begin{tabular}{lrrrrrr}
\toprule
\multirow{2}{*}{\textbf{$M_i$}} & \multicolumn{3}{c}{\textbf{Closed World}} & \multicolumn{3}{c}{\textbf{Background Tabs}} \\
\cmidrule(lr){2-4} \cmidrule(lr){5-7}
& \textbf{Top-1} & \textbf{Top-5} & \textbf{Top-10} & \textbf{Top-1} & \textbf{Top-5} & \textbf{Top-10} \\
\midrule
\M{1} & \WFPMOneTopOne\% & \WFPMOneTopFive\% & \WFPMOneTopTen\% & \WFPBGMOneTopOne\% & \WFPBGMOneTopFive\% & \WFPBGMOneTopTen\% \\
\rowcolor{tablerowgray}
\M{2} & \WFPMTwoTopOne\% & \WFPMTwoTopFive\% & \WFPMTwoTopTen\% & \WFPBGMTwoTopOne\% & \WFPBGMTwoTopFive\% & \WFPBGMTwoTopTen\% \\
\M{3} & \WFPMThreeTopOne\% & \WFPMThreeTopFive\% & \WFPMThreeTopTen\% & \WFPBGMThreeTopOne\% & \WFPBGMThreeTopFive\% & \WFPBGMThreeTopTen\% \\
\rowcolor{tablerowgray}
\M{4} & \WFPMFourTopOne\% & \WFPMFourTopFive\% & \WFPMFourTopTen\% & \WFPBGMFourTopOne\% & \WFPBGMFourTopFive\% & \WFPBGMFourTopTen\% \\
\bottomrule
\end{tabular}
\end{table}

Across all four machines, our classifier achieves top-1 accuracy between \WFPMFourTopOne\% and \WFPMThreeTopOne\%, correctly identifying the visited website in the vast majority of cases.
\M{3} (GT 710) achieves the highest accuracy at \WFPMThreeTopOne\%, demonstrating that the attack is effective even on low-end discrete GPUs.
The attack generalizes across all major browsers (Chrome, Safari, Firefox) and platforms (Linux, macOS, Windows).

\begin{figure}[t]
    \centering
    \def\svgwidth{\columnwidth}
    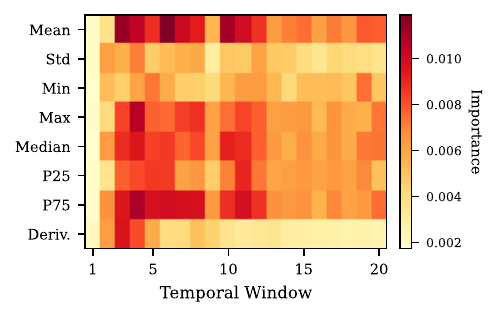
    \caption{Feature importance heatmap for website fingerprinting (\M{4}), over $N=20$ temporal windows of \SI{250}{\milli\second} each across the \SI{5}{\second} measurement period. Rows show statistical features, columns show windows.}
    \label{fig:feature_importance}
\end{figure}

Feature importance concentrates in the first half of the measurement period, while the second half contributes less important features.
This is an expected result because some websites are completely done loading within the first few seconds.
Furthermore, the first temporal window holds almost no important features.
This is also an expected result, because GPU activity can only happen after the
website has sent its GPU-activity inducing contents to the victim's browser
(e.g., JavaScript, HTML, CSS).
\autoref{fig:feature_importance} shows a feature importance heatmap for visual validation.

\noindent \textbf{Background Noise.}
To assess the robustness of website fingerprinting against background activity, we use the same
protocol detailed in \autoref{sec:evaluation:video} for opening background tabs before loading the 
main website.
\autoref{tab:fingerprinting_combined} reports the results.
As expected, the presence of background tabs decreases the accuracy values. 
Top-1 accuracy ranges from \WFPBGMTwoTopOne\% on \M{2} to \WFPBGMThreeTopOne\% on \M{3}, that is $31\times$ to $70\times$ better than the $1\%$ random baseline, so the attack remains feasible while the degradation is substantial on some machines.

\noindent \textbf{Open World Evaluation.}
While closed world website fingerprinting provides a useful benchmark, it does not reflect real-world conditions.
In practice, users visit websites outside any predefined set, and a
fingerprinting classifier must handle such unmonitored websites appropriately.
Studies show that website visits follow a power-law distribution, with 50\% of all traffic concentrated on approximately 3000 websites~\cite{xavier2024web}.

\begin{figure}[t]
\centering
\includegraphics[width=0.8\columnwidth]{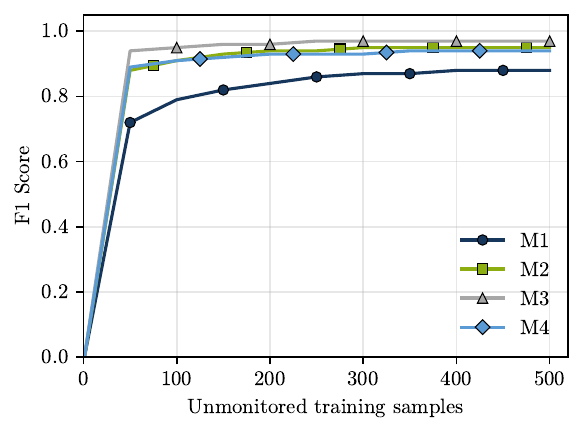}
\caption{Open world F1 score as a function of unmonitored training samples. Testing is performed on a fixed set of 2500 unmonitored websites.}
\label{fig:openworld-f1}
\end{figure}

We collect one sample each for 3000 additional websites drawn from outside the top 100.
Following methodology from prior work~\cite{sirinam2018deep,robustwebsitefp}, we train a classifier with an explicit ``unmonitored'' class.
We split the 3000 unmonitored websites evenly: 2500 are used to test the unmonitored class, and the remaining 500 are used for training.
We chose to train on 500 examples for the unmonitored class based on the relationship between the number of unmonitored websites used for training and the resulting F1 score, as shown in~\autoref{fig:openworld-f1}.
The results indicate that more than 500 samples yield only diminishing returns.
Since each website has only one sample, the training and test sets contain entirely non-overlapping websites.

\autoref{tab:openworld} summarizes the open world results.
We report precision (fraction of ``monitored'' predictions that are correct), recall (fraction of monitored websites correctly identified), and the false positive rate (fraction of unmonitored websites incorrectly classified as monitored).

\begin{table}[t]
\centering
\caption{Open world website fingerprinting results}
\label{tab:openworld}
\small
\begin{tabular}{lrrr}
\toprule
\textbf{Machine} & \textbf{Precision} & \textbf{Recall} & \textbf{FPR} \\
\midrule
\M{1} & \OWMOnePrecision\% & \OWMOneRecall\% & \OWMOneFPR\% \\
\rowcolor{tablerowgray}
\M{2} & \OWMTwoPrecision\% & \OWMTwoRecall\% & \OWMTwoFPR\% \\
\M{3} & \OWMThreePrecision\% & \OWMThreeRecall\% & \OWMThreeFPR\% \\
\rowcolor{tablerowgray}
\M{4} & \OWMFourPrecision\% & \OWMFourRecall\% & \OWMFourFPR\% \\
\bottomrule
\end{tabular}
\end{table}

The classifier achieves high precision (89--100\%) and low false positive rates ($<$1.4\%) across all machines, as shown in \autoref{tab:openworld}.
\autoref{fig:openworld-f1} shows how the F1 score varies with the number of unmonitored training samples.
With only a single unmonitored sample for each website, the classifier cannot distinguish monitored from unmonitored traffic.
However, \M{3} and \M{4} achieve stable F1 scores above 93\% with as few as 50 training samples, and \M{2} reaches 93\% at 150 samples.
\M{1} requires more data, reaching 88\% F1 at 500 samples.
These results indicate that the classifier reliably identifies monitored websites while correctly rejecting the vast majority of unmonitored traffic, and that the approach is robust to limited unmonitored training data.
We chose to measure success with the F1 score to account for the skewed distribution of labels (2500 unmonitored vs.\ 300 monitored) in the test set.

\noindent \textbf{Cross-Browser Attack.}
We run our monitoring JavaScript in Firefox on \M{3} while the victim visits websites in Chrome, with the setup otherwise identical to \autoref{sec:evaluation:fingerprinting}.
The classifier achieves \XBTopOne\% top-1 accuracy, \XBTopFive\% top-5, and \XBTopTen\% top-10.
The channel therefore also works across browsers in the one configuration we report (Firefox observing Chrome on \M{3}).

\subsection{History Inference Prototype}
\label{sec:evaluation:history}

As a final, exploratory experiment, we test whether the probe can resolve the
rendering difference that browsing history produces in the address bar.
We stress that this is a prototype rather than a deployable attack.
Unlike the two attacks above, it assumes the attacker already knows which
candidate site the victim types and in which time window, and it runs with
address-bar search suggestions disabled and keystrokes scripted at a fixed
rhythm.

When a user types an address, the browser renders a dropdown of suggestions
drawn from the local browsing history.
A previously visited site produces a matching suggestion whereas an unvisited one
does not, so the rendering activity differs between the two cases.
We test whether \toolname{} can distinguish these two cases from a background tab.

\noindent \textbf{Setup.}
We use the 100 most visited websites according to
Similarweb~\cite{similarwebtop100} as targets, the same list as our website
fingerprinting evaluation.
For each target we derive a \emph{present} history containing all 100 sites and
an \emph{absent} history with only the target removed.
With \toolname{} in a background tab, we type each target into the address bar 30
times under each history, yielding 6\,000 traces.
Keystrokes are scripted at a fixed \SI{120}{\milli\second} rhythm, identical for
both cases, and search suggestions are disabled so that only local history
renders.

\noindent \textbf{Results.}
We train a separate present-versus-absent detector per target site, using the
same feature extraction and hyperparameter grid as our other experiments
(\autoref{sec:evaluation}), evaluated with five-fold cross-validation since the
60 traces per site are too few for a single held-out split.
\autoref{tab:history} reports the per-site median F1-score, precision, and recall
(positive class: the site is present).
Median per-site F1 reaches \HLMOneFone\% on \M{1}, \HLMThreeFone\% on \M{3},
\HLMTwoFone\% on \M{2}, and \HLMFourFone\% on \M{4}.
Because the detector is told which site and window to inspect, these numbers
quantify the probe's sensitivity to the rendering difference, not a full
history-recovery attack.

\begin{table}[t]
\centering
\caption{History-inference prototype over the 100 target sites (present vs.\ absent), as the per-site median F1-score, precision, and recall, following prior history-sniffing work~\cite{renderingcontention, pixelthief}. The last column counts sites detected with F1\,$\geq$\,0.90.}
\label{tab:history}
\small
\begin{tabular}{lrrrr}
\toprule
\textbf{Machine} & \textbf{F1} & \textbf{Precision} & \textbf{Recall} & \textbf{Sites F1\,$\geq$\,0.90} \\
\midrule
\M{1} & \HLMOneFone\% & \HLMOnePrec\% & \HLMOneRec\% & \HLMOneSites \\
\rowcolor{tablerowgray}
\M{2} & \HLMTwoFone\% & \HLMTwoPrec\% & \HLMTwoRec\% & \HLMTwoSites \\
\M{3} & \HLMThreeFone\% & \HLMThreePrec\% & \HLMThreeRec\% & \HLMThreeSites \\
\rowcolor{tablerowgray}
\M{4} & \HLMFourFone\% & \HLMFourPrec\% & \HLMFourRec\% & \HLMFourSites \\
\bottomrule
\end{tabular}
\end{table}

\subsection{Sampling Rate Ablation}
\label{sec:evaluation:ablation}

\begin{table}[t]
\centering
\caption{Accuracy under reduced sampling frequency for our two attacks, on \M{1}.}
\label{tab:ablation}
\begin{threeparttable}
\small
\begin{tabular}{lrrrr}
\toprule
\textbf{Attack} & \textbf{full} & \textbf{10\,kHz} & \textbf{1\,kHz} & \textbf{100\,Hz} \\
\midrule
\rowcolor{tablerowgray}
Website FP & \AblWFPFull\% & \AblWFPTenK\% & \AblWFPOneK\% & \AblWFPHundred\% \\
\quad loss (pp) & baseline & $-7.3$ & $-24.3$ & $-64.7$ \\
\rowcolor{tablerowgray}
Video FP & \AblVFPFull\% & \AblVFPTenK\% & \AblVFPOneK\% & \AblVFPHundred\% \\
\quad loss (pp) & baseline & $-4.7$ & $-34.0$ & $-70.0$ \\

\bottomrule
\end{tabular}

\end{threeparttable}
\end{table}

To validate our design rationale of high-frequency probing, we re-evaluate our experimental results under reduced sampling frequency by downsampling our collected traces.
Both attacks lose accuracy at every reduced sampling frequency (\autoref{tab:ablation}), supporting our high-frequency probing approach on \M{1}. 
This over-estimates the accuracy scores for the low-frequency configurations, because our probe at a lower rate cannot fill the command buffer fast enough to cause the backpressure effect, as quantified in \autoref{ssec:probe}.
Together with the comparison with \sider (\autoref{sec:evaluation:video}), this shows that our attacks benefit from sampling rates beyond the display refresh rate.
Across machines, however, a higher sampling rate does not necessarily lead to more successful attacks, because a different GPU may yield a less informative side channel, be it because of different microarchitectural properties or different GPU drivers.
\M{3} illustrates this: it samples at only \SI{4.6}{\kilo\hertz}, roughly five times slower than \M{1} at \SI{24.5}{\kilo\hertz}, yet attains our best website fingerprinting result (\WFPMThreeTopOne\% against \WFPMOneTopOne\% on \M{1}).

\section{Countermeasures}
\label{sec:discussion:limitations}

\noindent \textbf{Detectability.}
Our probe is not designed to be stealthy.
To reach sampling rates of up to \SI{\RateHi}{\kilo\hertz}, it submits GPU tasks far more frequently than legitimate web content, which is bound to the display refresh rate.
This makes the attack detectable in principle. However, no current browser monitors the rate of GPU task submissions for this purpose, so the attack remains practical on today's browsers.

\noindent \textbf{Reducing Timing Precision.}
Due to the Spectre~\cite{spectre} attack, browser vendors reduce the precision of
\texttt{performance.now()} to 0.1\,ms in Chromium and 1\,ms in Safari and
Firefox, and restrict indirect timing methods such as \texttt{SharedArrayBuffer}.
However, websites can restore high-resolution timing (5\,\textmu s in Chromium,
20\,\textmu s in Safari and Firefox) by enabling COOP and COEP headers.
Since some applications legitimately require precise timing, removing this
capability entirely would break existing functionality.

Since COOP+COEP headers are not strictly necessary for our attack, \toolname
remains a valid attack vector for third-party iframes (e.g., malicious
advertisements).
We measure the resilience of \toolname against reduced timer precision by
simulating coarser timing.
We test three precision levels: browser-specific precision with (1) and without
(2) COOP+COEP headers, and (3) Tor
Browser's aggressive 100\,ms precision, which is the most restrictive timer
available in any major browser. 
\autoref{tab:mitigation} shows the results.

\begin{table}[t]
\centering
\caption{Attack accuracy under reduced timer precision.}
\label{tab:mitigation}
\footnotesize
\begin{tabular}{llrr}
\toprule
\textbf{Machine} & \textbf{Precision} & \textbf{Video} & \textbf{Website} \\
\midrule
\M{1} & Baseline & \VFPMOneThirty\% & \WFPMOneTopOne\% \\
\rowcolor{tablerowgray}
\M{1} & Chrome (0.1\,ms) & \MitMOneChromeVFP\% & \MitMOneChromeWFP\% \\
\M{1} & Tor (100\,ms) & \MitMOneTorVFP\% & \MitMOneTorWFP\% \\
\midrule
\M{2} & Baseline & \VFPMTwoThirty\% & \WFPMTwoTopOne\% \\
\rowcolor{tablerowgray}
\M{2} & Safari (1\,ms) & \MitMTwoSafariVFP\% & \MitMTwoSafariWFP\% \\
\M{2} & Tor (100\,ms) & \MitMTwoTorVFP\% & \MitMTwoTorWFP\% \\
\midrule
\M{3} & Baseline & \VFPMThreeThirty\% & \WFPMThreeTopOne\% \\
\rowcolor{tablerowgray}
\M{3} & Firefox (1\,ms) & \MitMThreeFFVFP\% & \MitMThreeFFWFP\% \\
\M{3} & Tor (100\,ms) & \MitMThreeTorVFP\% & \MitMThreeTorWFP\% \\
\midrule
\M{4} & Baseline & \VFPMFourThirty\% & \WFPMFourTopOne\% \\
\rowcolor{tablerowgray}
\M{4} & Firefox (1\,ms) & \MitMFourFFVFP\% & \MitMFourFFWFP\% \\
\M{4} & Tor (100\,ms) & \MitMFourTorVFP\% & \MitMFourTorWFP\% \\
\bottomrule
\end{tabular}
\end{table}

At browser-default precision levels, both attacks remain effective.
Video fingerprinting achieves \MitMThreeFFVFP--\MitMTwoSafariVFP\% and website fingerprinting retains \MitMTwoSafariWFP--\MitMThreeFFWFP\% accuracy, depending on the machine.
These results confirm that the standard browser mitigations targeting Spectre (which exploits nanosecond-scale timing) are insufficient against our attack operating at the microsecond-to-millisecond scale.

The aggressive 100\,ms timer precision reduction strongly degrades both attacks.
Video fingerprinting falls to \MitMOneTorVFP--\MitMThreeTorVFP\% (2\% random baseline for 50 classes), which is at chance on three of four machines.
Website fingerprinting drops to \MitMTwoTorWFP--\MitMThreeTorWFP\% (1\% random baseline for 100 classes) and remains above random on three of four machines.
At this precision, individual GPU task durations (typically 30--50\,\textmu s) round to zero, removing most of the timing signal.
While Tor's aggressive timer rounding provides substantial protection, it comes at the cost of breaking legitimate timing-sensitive applications and is unlikely to be adopted by mainstream browsers.

Given both the functionality trade-offs and our experimental results, we conclude that moderate timer precision reduction (0.1--1\,ms) is not a viable standalone mitigation, though aggressive reduction (100\,ms) substantially reduces the leakage for privacy-focused browsers willing to accept the usability cost.

\noindent \textbf{Rate Limiting.}
Our attack relies on high-frequency probing of WebGL APIs.
Rate limiting could delay requests that exceed a threshold, thereby disrupting the most important building block any exploit code would likely use.
However, this risks breaking legitimate applications that rely on frequent GPU queries, such as real-time rendering or performance monitoring.
Determining which API functions to restrict, and at what threshold, remains an open question, since the core mechanism showcased in \autoref{sec:attack} can be implemented in many different ways.

\noindent \textbf{Permission Model.}
As a practical countermeasure, browsers could combine rate limiting with a permission prompt, similar to camera or microphone access~\cite{drivebyattack}.
Websites requiring high-frequency GPU access would request user permission. Untrusted sites would remain rate-limited by default.
Browser vendors could maintain an allowlist of trusted origins to reduce user friction.
A preliminary analysis of the data obtained in \autoref{sec:causation} reveals that the attacker's frequent probing is highly distinguishable from the rather moderate GPU task submission frequency of legitimate JavaScript.
The attacker's GPU tasks are submitted $108.2\times$ more frequently than those from the second-most-frequent sequence (95\% CI: $106.3$--$109.8\times$).
Even in the worst case, the attacker's GPU tasks occurred $7.5\times$ more frequently.
We conclude that the high-frequency probing typical of an exploit is rare during normal web usage, making it a reasonable trigger for a permission prompt.

\section{Conclusion}
\label{sec:conclusion}

In this paper, we presented \toolname, a browser-only probing mechanism
that exploits GPU contention.
Our probe combines a minimal GPU task with \texttt{gl.finish}, allowing attackers to
monitor GPU queue load at a high sampling rate.
We design our attack by investigating the browser-to-GPU pipeline, which reveals
how victim GPU work becomes observable from sandboxed JavaScript. 
\toolname is the first browser-based hardware side channel to perform video
fingerprinting.
We demonstrate the generality of our approach across multiple GPUs, browsers,
and operating systems, and validate it through several realistic attack
scenarios. 
This work provides a clearer understanding of how GPU contention
in browsers can be systematically leveraged by a web
adversary.

\section{Ethical Considerations}
\label{sec:ethics}

We discuss the ethical considerations of \toolname with respect to the primary
stakeholders.

\noindent \textbf{Browser Users.}
The primary stakeholders are browser users, whose privacy may be harmed by the
proposed attacks.
To mitigate this threat, we have responsibly contacted the major browser
maintainers (i.e., Google, Apple, and Mozilla) and shared our insights.

\noindent \textbf{Browser Maintainers.}
All browser maintainers have acknowledged the risk of our attack.
However, they currently prioritize other classes of vulnerabilities and
decided not to implement mitigations immediately.
In the meantime, we continue to work with the maintainers on the remedies
discussed in \autoref{sec:discussion:limitations}.
The implementation of such mechanisms, however, falls outside the scope of this
paper.

\noindent \textbf{Security Community.}
In addition, the entire security community will benefit from our insights.
Although our finding may be potentially misused for malicious purposes, by
releasing our artifacts and disseminating our results, we intend to be
transparent and help future browser developers to avoid our attack by design.

\noindent \textbf{Conducting the Experiments.}
Our experiments involved no human subjects: every trace was recorded on our own
machines (\autoref{tab:machines}) with scripted victim activity.
Saturating the command queue can delay the victim's concurrent GPU work, an
effect confined to those machines.

\section{Data Availability}
\label{sec:openscience}

To foster future research, we will release all artifacts necessary to reproduce
our results upon acceptance, including the proof-of-concept attack code,
analysis scripts, and datasets.
The repository will contain detailed instructions for reproducing each experiment,
as well as documentation of our codebase and data collection process.
The core probe implementation is in \texttt{main\_testing/js/gpuscope.js} and
\texttt{main\_testing/js/monitor.js}. Artifacts corresponding to the experiments
in \autoref{sec:attack} and \autoref{sec:causation} are available in
\texttt{design\_justification} and \texttt{root\_cause}, respectively.
The top-level script
\texttt{full\_eval\_for\_browser.py} runs the full evaluation for website
fingerprinting and video fingerprinting for a specified
browser (cf.\ \autoref{sec:evaluation} and
\autoref{sec:discussion:limitations}).

\section*{Acknowledgments}

Claude (Anthropic) was used to assist with editorial work throughout this
man\-u\-script and with parts of the analysis tooling released with our
artifacts.
All outputs were inspected by the authors to ensure accuracy and originality.

\bibliographystyle{IEEEtran}
\bibliography{bib}

\end{document}